\documentclass[aps,prd,11pt,longbibliography]{revtex4-2}
\usepackage{amsmath,amssymb,graphicx}
\usepackage[caption=false]{subfig}
\usepackage[hypertexnames=false]{hyperref}
\hypersetup{hidelinks}

\hypersetup{pdftitle={Absorption and scattering of massless scalar waves by nonminimal Einstein-Yang-Mills black holes},pdfauthor={Yu-Xuan Wang, Yun Soo Myung, Lina Zhang, Ming Zhang, De-Cheng Zou}}
\graphicspath{{figures/}}
\newcommand{\rh}{r_h}
\newcommand{\sabs}{\sigma_{\rm abs}}
\newcommand{\sgeo}{\sigma_{\rm geo}}
\newcommand{\phinf}{\phi_\infty}

\begin{document}

\title{Absorption and scattering of nonminimal scalar waves by nonminimal Einstein--Yang--Mills black holes}

\author{Yu-Xuan Wang$^{1}$\footnote{wangyuxuan@jxnu.edu.cn},
Yun Soo Myung$^{2}$\footnote{ysmyung@inje.ac.kr},
Lina Zhang$^{3}$\footnote{linazhang@hnit.edu.cn},
Ming Zhang$^{4}$\footnote{mingzhang0807@126.com},
and De-Cheng Zou$^{1}$\footnote{corresponding author: dczou@jxnu.edu.cn}}

\affiliation{\vspace{0.8em}$^{1}$School of Physics, Jiangxi Normal University, Nanchang 330022, China\\
$^{2}$Center for Quantum Spacetime, Sogang University, Seoul 04107, Republic of Korea\\
$^{3}$College of Science, Hunan Institute of Technology, Hengyang 421002, China\\
$^{4}$Faculty of Science, Xi'an Aeronautical University, Xi'an 710077, China}

\date{\today}

\begin{abstract}
 Using partial waves, we study nonminimal scalar absorption and scattering by nonminimal Einstein--Yang--Mills (nEYM) black holes in nonminimally scalar coupled to the  nEYM theory. The nEYM black holes are described by mass $M$, magnetic Yu-Yang charge $Q$, and curvature coupling to Yang-Mills field $\xi$.
 Here, we include three scalar couplings of $\alpha=0,1/6,-1/6$ to Ricci scalar. For a minimal coupling of $\alpha=0$, matching the horizon radius and the critical or glory impact parameter with Reissner--Nordstr\"om (RN) black holes gives similar absorption spectra or angular scattering shapes, respectively, while the scattering magnitudes still differ from those of the RN reference. A nonminimal coupling to the Ricci scalar enhances or suppresses the low-frequency absorption and  affects weakly  the angular distributions at the frequencies considered. At  conformal coupling of $\alpha=1/6$, the ratio of zero-frequency to capture cross sections exceeds the nondegenerate  RN upper bound of $16/27$ in the nEYM region extending far from extremality, so that nondegenerate  RN black holes do not reproduce both cross sections.  Examining  the Hayward, Bardeen, and Frolov black holes, we find that near-extremal Frolov black holes allow  to cross this upper bound.
\end{abstract}
\maketitle

\section{Introduction}
\label{sec:intro}

Absorption and scattering of probe waves offer complementary ways to study black-hole exteriors. For a minimally coupled massless scalar, the zero-frequency absorption cross section of a static, asymptotically flat black hole equals its horizon area~\cite{Das:1996we,Higuchi:2001si}. At high frequencies, the cross section oscillates around the geometric capture cross section $\pi b_c^2$, with the leading oscillation captured by the unstable circular null orbit~\cite{Decanini:2011xi}, while the backward glory is governed by the impact parameter $b_g$ of rays deflected by $\pi$ (backward deflection). These scales also enter comparisons of black-hole shadows~\cite{Lima:2021las}. Regular black holes, including the Bardeen, Hayward, Ay\'on-Beato--Garc\'ia and Frolov solutions, have been compared with RN black holes, with similar absorption spectra or angular distributions found in several matched cases~\cite{Bardeen:1968,Hayward:2005gi,Frolov:2016pav,Paula:2020yfr,dePaula:2022kzz,dePaula:2023muc,Tang:2026mem}. Other studies have considered massive scalar probes and black holes with scalar hair~\cite{dePaula:2026tpx,Zhang:2026nxn}. Since adjusting the mass and charge of a fixed RN reference can reduce some differences~\cite{Konoplya:2026qql}, comparison with the full RN family is also relevant.

Nonminimal Einstein--Yang--Mills (nEYM) theory provides a promising setup in which the scalar probe can respond directly to the curvature when including nonminimal scalar coupling to Ricci scalar.  For the magnetic Wu--Yang ansatz, the nEYM theory  admitted exact regular black holes~\cite{Balakin:2006gv,Balakin:2015gpq}. The solution reduces to the magnetic RN black hole when the nonminimal coupling vanishes ($\xi=0$), while a nonzero coupling ($\xi\not=0$) gives a nonvanishing Ricci scalar outside the horizon. Previous studies of this geometry were done by  considering quasinormal modes, grey-body factors and high-frequency absorption for minimally coupled fields~\cite{Ji:2025nlc,Shaukat:2026log,Lutfuoglu:2025ljm,Lutfuoglu:2026cpc,Jia:2026ahw}. Analytical bounds on bosonic and fermionic grey-body factors were obtained in Ref.~\cite{AlBadawi:2023EYM}, while neutral and charged massive scalar clouds were studied in Ref.~\cite{Bolokhov:2026ezi}.  We are sure that a complementary probe is a neutral massless scalar nonminimally coupled to the Ricci scalar.  Curvature coupling can modify low-frequency absorption in de~Sitter and anti-de~Sitter spacetimes~\cite{Crispino:2013pya,Panotopoulos:2016wuu}, alter grey-body factors of regular black holes~\cite{Calza:2025yfm} and produce a static scalar mode at the onset of scalarization~\cite{Herdeiro:2019yjy}. Related probes included scalar fields with an effective mass set by the stress-tensor trace in scalar--tensor theories~\cite{Cardoso:2013fwa,Cardoso:2013opa,Li:2026ayn} and nonminimal scalar--electromagnetic couplings, which can also lead to scalarization of charged black holes ~\cite{Herdeiro:2018wub,Zou:2019ays,Zhang:2024bfu,Cai:2025ejd}.

On this basis, we begin by comparing the absorption and scattering of minimally coupled scalar waves by nEYM and RN black holes at matched horizon and null-geodesic scales. We then examine a $\alpha \phi^2 R$ coupling, which leaves the RN wave equation unchanged because of  $R=0$ but it modifies the scalar response in the nEYM exterior, where $R<0$. To test whether this response distinguishes nEYM from the entire non-extremal RN family, we use the ratio of the zero-frequency absorption cross section to the geometric capture cross section. We wish to evaluate this ratio for Hayward, Bardeen and Frolov black holes and calculate the finite-frequency absorption and scattering.

Our work is organized as follows. Section~\ref{sec:model} introduces the nEYM geometry and the null geodesics. In Sec.~\ref{sec:probes}, we develop the partial-wave approach and the zero-frequency limit. The minimally coupled absorption and scattering, including the comparison with RN black holes at matched impact parameters, are presented in Sec.~\ref{sec:family}. Section~\ref{sec:zero} is devoted to the zero-frequency response, the RN band and other regular black holes. Section~\ref{sec:finite} presents the finite-frequency absorption and scattering, and Sec.~\ref{sec:conclusion} gives the conclusions and discussion. Throughout this work we use $G=c=\hbar=1$ and the metric signature $(-,+,+,+)$.

\section{The \texorpdfstring{\NoCaseChange{nEYM}}{nEYM} black hole and null geodesics}
\label{sec:model}

\subsection{Bald background geometry and parameter space}
\label{sec:background}

{\bf Our action of nEYM theory with nonminimal scalar coupling to Ricci scalar reads as ~\cite{Balakin:2006gv,Balakin:2015gpq,Zou:2019ays}
\begin{equation}
S=\int d^4x\sqrt{-g}\left[\frac{R}{8\pi}-\frac12F^a_{ik}F_a^{ik}+\frac12\mathcal R^{ikmn}F^a_{ik}F_{a\,mn}-\frac{1}{8\pi}\Big(\alpha \phi^2 R+\partial_\mu\phi\partial^\mu\phi\Big)\right],
\label{eq:action}
\end{equation}
where $R$ is the Ricci scalar and $F^a_{ik}$ is the SU(2) Yang--Mills field strength with group index $a=1,2,3$. Here, $\alpha$ represents a nonminimal scalar coupling constant. }  The susceptibility tensor defined by 
\begin{equation}
\begin{aligned}
\mathcal R^{ikmn}={}&\frac{q_1}{2}R\left(g^{im}g^{kn}-g^{in}g^{km}\right)\\
&+\frac{q_2}{2}\left(R^{im}g^{kn}-R^{in}g^{km}+R^{kn}g^{im}-R^{km}g^{in}\right)\\
&+q_3R^{ikmn}
\end{aligned}
\label{eq:susceptibility}
\end{equation}
contains Ricci scalar $R$, Ricci tensor $R^{ik}$, and  Riemann tensor $R^{ikmn}$ with three nonminimal curvature coupling constants $q_1$, $q_2$ and $q_3$.  For the magnetic Wu--Yang ansatz and the choice $(q_1,q_2,q_3)=(-\xi,4\xi,-6\xi)$, where $\xi>0$ has dimension length$^2$, the static and spherically symmetric solution with $\phi=0$ has the line element~\cite{Balakin:2015gpq}
\begin{equation}
\begin{aligned}
ds^2_{\rm nEYM}&=-f(r)\,dt^2+\frac{dr^2}{f(r)}+r^2\left(d\theta^2+\sin^2\theta\,d\varphi^2\right),\\
f(r)&=1+\frac{r^4}{r^4+2\xi Q^2}\left(-\frac{2M}{r}+\frac{Q^2}{r^2}\right).
\end{aligned}
\label{eq:metric}
\end{equation}
Here, $M$ and $Q$ denote the ADM mass and the magnetic charge in geometrized units, respectively, and $Q$ is treated as a continuous parameter in the comparisons below. For $Q\neq0$ and $\xi>0$, the metric and its curvature invariants are finite at $r=0$, while the gauge invariant $F^a_{ik}F_a^{ik}$ diverges there~\cite{Balakin:2006gv}. The two limiting cases of $\xi=0$ and $Q=0$ correspond to the magnetic RN and Schwarzschild black holes, respectively.

As in Ref.~\cite{Tang:2026mem}, we measure lengths in units of the outer horizon radius $\rh$. With this normalization, all configurations compared share the horizon area $A_h=4\pi\rh^2$, and differences in the zero-frequency absorption arise solely from the response of the probe field. It is convenient to introduce new variables of $x=r/\rh$, $q=|Q|/\rh$, $\zeta=\xi/\rh^2$, $u=q^2$ and $a=2\zeta u$. At fixed $\xi$, $\sqrt\zeta=\sqrt\xi/\rh$ is the nonminimal length in units of the horizon radius, and $\zeta\simeq1$ corresponds to $\rh\simeq\sqrt\xi$. The condition $f(1)=0$ then fixes the mass and
\begin{equation}
\begin{aligned}
f(x)&=1-\frac{2mx^3-ux^2}{x^4+a}, & 2m&=\frac{2M}{\rh}=1+u+a,\\
f'(1)&=\frac{\delta}{1+a}, & \delta&=1-u-3a.
\end{aligned}
\label{eq:fx}
\end{equation}
Primes denote differentiation with respect to the displayed radial variable, $r$ or $x$. In expressions written in $x$, we set $\rh=1$. In particular, $R$ denotes $\rh^2R_{\rm phys}$, where $R_{\rm phys}$ is the dimensional Ricci scalar. From Eq.~\eqref{eq:fx}, the dimensionless mass $m=(1+u+a)/2$ increases with both $u$ and $a$. Thus, configurations compared at equal $\rh$ have different ADM masses, as in the fixed-horizon comparisons for Frolov black holes~\cite{Tang:2026mem}.

To identify the outer horizon, we write
\begin{equation}
f=\frac{(x-1)\,C(x)}{x^4+a},\qquad C(x)=x^3-(u+a)x^2-ax-a,
\label{eq:Cx}
\end{equation}
where $C(1)=\delta$ and $C$ increases for $x\ge1$. Therefore, $x=1$ indicates a non-degenerate outer horizon for $u,a\ge0$ and $\delta>0$, while $\delta=0$ represents the degenerate horizon. Moreover, one has 
\begin{equation}
f'=\frac{2xK(x)}{(x^4+a)^2},\qquad K(x)=mx^5-ux^4-3max+au,
\label{eq:fprime}
\end{equation}
where $K$ increases for $x\ge1$ from $K(1)=(1+a)\delta/2\ge0$, so that $f'\ge0$ outside the horizon.

\begin{figure}[!htbp]
\centering
\includegraphics[width=0.62\textwidth]{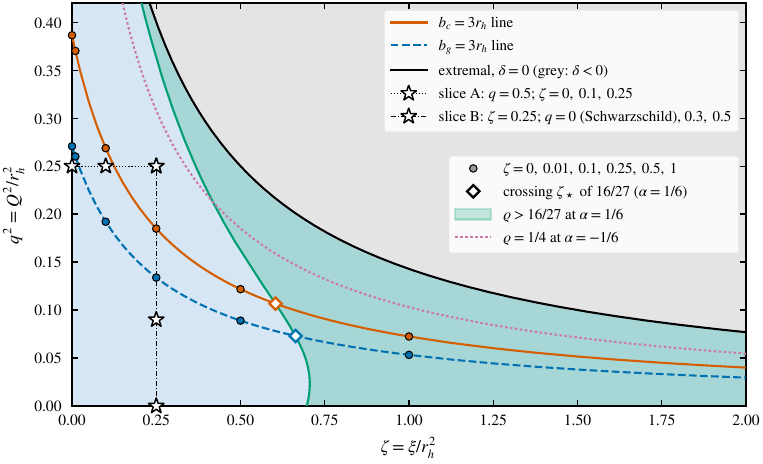}
\caption{Parameter space of the nEYM black hole in the $(\zeta,q^2)$ plane at fixed $\rh$. The extremal curve $\delta=0$ bounds the region $q^2<1/(1+6\zeta)$ with a nondegenerate outer horizon. The two matched lines start from their RN references on the $q^2$-axis, with the RN point and five nonzero values of $\zeta$ marked on each line. Stars mark the slice configurations listed in Table~\ref{tab:slices}.}\label{fig:domain}
\end{figure}

In Fig.~\ref{fig:domain}, we show the parameter space in the $(\zeta,q^2)$ plane. Non-extremal configurations satisfy $0\le q^2<1/(1+6\zeta)$, with the extremal curve $\delta=0$ bounding this region. To access  finite-frequency nEYM calculations, we  use $\delta\ge0.1$, while the two-dimensional static scan extends to $\delta\ge0.01$. Separate near-extremal sequences are considered in Sec.~\ref{sec:throat} and the response boundaries are discussed in Sec.~\ref{sec:band}. The diamonds denote  the local crossings $\zeta_\star$ of $\varrho(1/6)=16/27$. The shaded region satisfies a bound of $\varrho(1/6)>16/27$ and the dotted curve shows $\varrho(-1/6)=1/4$.

In addition to the two matched lines of Sec.~\ref{sec:matched}, two one-parameter slices are used to display the geodesic and wave properties of the family for the minimally coupled scalar. Slice~A has fixed $q=0.5$ with $\zeta=0$, $0.1$, $0.25$, and slice~B has fixed $\zeta=0.25$ with $q=0$, $0.3$, $0.5$. The member $\zeta=0$ of slice~A represents the magnetic RN black hole, and the member $q=0$ of slice~B denotes the Schwarzschild black hole. The two slices share the configuration $q=0.5$, $\zeta=0.25$, giving five distinct configurations in total. We note that null geodesics do not depend on the scalar coupling $\alpha$. In this and later figures, Schw. denotes the Schwarzschild configuration at $q=0$.

The Ricci scalar of Eq.~\eqref{eq:metric}, in our sign convention, is computed as 
\begin{equation}
\begin{aligned}
R(x)&=-f''-\frac{4f'}{x}+\frac{2(1-f)}{x^2}=-\frac{4a\,P(x)}{(x^4+a)^3},\\
P(x)&=6mx^5-5ux^4-10max+3ua,
\end{aligned}
\label{eq:ricci}
\end{equation}
where the derivatives are taken with respect to $x$ at fixed $m$. It vanishes identically for $a=0$, i.e., for  RN and Schwarzschild configurations, and decays as $R\simeq-24ma/x^7$ at large $x$. In the nEYM exterior, the Ricci scalar has a fixed sign. For $P(x)$ of Eq.~\eqref{eq:ricci}, $P(1)=(1+a)(1+a+2\delta)>0$ and $P'(x)>0$ for $x\ge1$, so that
\begin{equation}
R(x)<0\qquad (x\ge1,\ a>0,\ \delta\ge0).
\label{eq:Rneg}
\end{equation}
In dimensional units, the central value is given by $R_{\rm phys}(0)=-6/\xi$ in our convention, while $R_{\rm phys}(0)=+6/\xi$ in Ref.~\cite{Balakin:2015gpq}. Since the four-dimensional Maxwell stress tensor and that of the minimal Einstein--Yang--Mills sector are traceless, we note that the nonvanishing $R$ of the nEYM exterior arises entirely from the nonminimal curvature--Yang--Mills terms in the field equations~\cite{Balakin:2006gv,Balakin:2015gpq}, in agreement with the overall factor $a$ in Eq.~\eqref{eq:ricci}.

\subsection{Null geodesics and semiclassical cross sections}
\label{sec:geodesics}

The two length scales used in the comparisons below are determined by the null geodesics of Eq.~\eqref{eq:metric}. For equatorial null geodesics, the conserved energy $E=f\dot t$ and angular momentum $L=r^2\dot\varphi$ define the impact parameter $b=L/E$, and the radial equation reads
\begin{equation}
\dot r^{\,2}=E^2-f(r)\frac{L^2}{r^2},
\label{eq:nullradial}
\end{equation}
where a dot denotes differentiation with respect to an affine parameter. The unstable circular null orbit $r_c$, the critical impact parameter $b_c$ and the geometric capture cross section $\sgeo$ are given by
\begin{equation}
2f(r_c)-r_cf'(r_c)=0,\qquad b_c=\frac{r_c}{\sqrt{f(r_c)}},\qquad \sgeo=\pi b_c^2 .
\label{eq:photonsphere}
\end{equation}
For Eq.~\eqref{eq:metric}, the outer photon-sphere radius is unique in the exterior, because the polynomial $(2f-xf')(x^4+a)^2$, written in powers of $x-1$, has coefficients with exactly one sign change. Null rays with $b<b_c$ are captured by the black hole, and those with $b>b_c$ are scattered back to infinity. The orbital frequency and the Lyapunov exponent of the photon sphere are
\begin{equation}
\Omega_c=\frac{1}{b_c},\qquad \Lambda_c^2=\frac{f_c\left(2f_c-r_c^2f''_c\right)}{2r_c^2},\qquad f_c=f(r_c),
\label{eq:lyapunov}
\end{equation}
and we denote their ratio by $\eta_c=\Lambda_c/\Omega_c=\Lambda_cb_c$.

\begin{figure}[!htbp]
\centering
\subfloat[\enspace slice~A, $q=0.5$, $b=3\rh$]{
\includegraphics[width=0.32\textwidth]{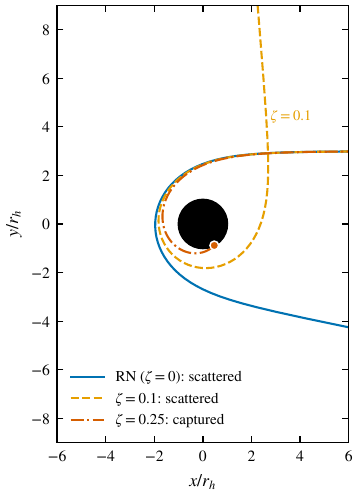}\label{fig:geodesics:a}}
\hfill
\subfloat[\enspace slice~B, $\zeta=0.25$, $b=3\rh$]{
\includegraphics[width=0.32\textwidth]{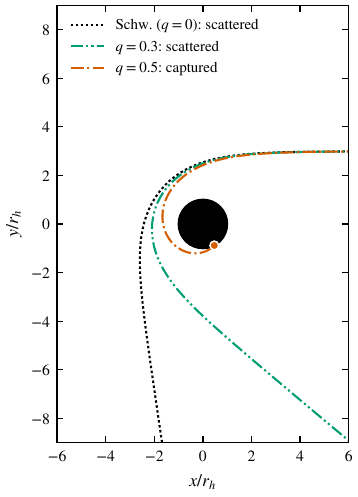}\label{fig:geodesics:b}}
\hfill
\subfloat[\enspace $q=0.3$, $\zeta=0.25$, $b_c=2.7812\,\rh$]{
\includegraphics[width=0.32\textwidth]{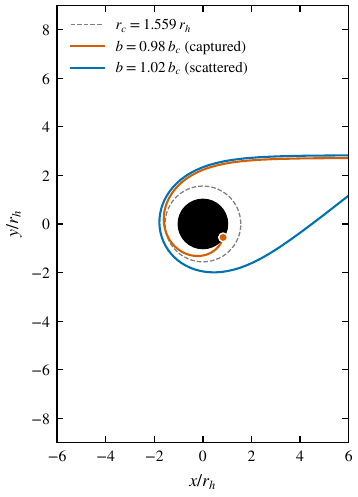}\label{fig:geodesics:c}}
\caption{Null geodesics incident from $r=100\,\rh$ with impact parameter $b$. At $b=3\rh$, only the configuration $q=0.5$, $\zeta=0.25$ captures the ray in panels (a) and (b). Panel (c) shows the configuration $q=0.3$, $\zeta=0.25$ at $b=0.98\,b_c$ and $1.02\,b_c$. The dashed curve marks the photon sphere at $r_c=1.559\,\rh$, and the black disk denotes the outer horizon.}\label{fig:geodesics}
\end{figure}

For a scattered ray with $b>b_c$, the deflection angle is
\begin{equation}
\Theta(b)=2\int_{r_t}^{\infty}\frac{b\,dr}{r^2\sqrt{1-b^2f/r^2}}-\pi,
\label{eq:deflection}
\end{equation}
where the turning point $r_t$ is the largest root of $b^2f(r_t)=r_t^2$. We define the glory impact parameter $b_g$ by the backward-deflection condition $\Theta(b_g)=\pi$. Table~\ref{tab:slices} lists $r_c$, $b_c$, $\eta_c$ and $b_g$ for the five slice configurations. Along both slices, $b_c$ and $b_g$ increase with the varied parameter, as does the ADM mass. Consequently, at $b=3\rh$ in Fig.~\ref{fig:geodesics}, only the configuration with $b_c>3\rh$ captures the ray. In Fig.~\ref{fig:geodesics:c}, the ray with $b$ slightly below $b_c$ crosses the photon sphere and is captured, whereas the ray with $b$ slightly above $b_c$ stays outside it and is scattered. 

\begin{table}[!htbp]
\caption{Null-geodesic scales of the five distinct slice configurations ($\rh=1$): outer photon-sphere radius $r_c$, critical impact parameter $b_c$, $\eta_c=\Lambda_cb_c$, and glory impact parameter $b_g$, Eq.~\eqref{eq:deflection}. The parameter $\delta=1-q^2-6\zeta q^2$ measures the distance from extremality. The row with $q=0$ represents the Schwarzschild black hole.}
\label{tab:slices}
\centering
\small
\setlength{\tabcolsep}{4pt}%
\begin{tabular}{ccccccc}
\hline\hline
$q$ & $\zeta$ & $\delta$ & $r_c$ & $b_c$ & $\eta_c$ & $b_g$\\
\hline
0.0 & -- & 1.000 & 1.500000 & 2.598076 & 1.000000 & 2.678479\\
0.5 & 0.00 & 0.750 & 1.553054 & 2.841241 & 0.890338 & 2.972223\\
0.5 & 0.10 & 0.600 & 1.610737 & 2.968048 & 0.859834 & 3.110607\\
0.5 & 0.25 & 0.375 & 1.709565 & 3.165815 & 0.834007 & 3.321602\\
0.3 & 0.25 & 0.775 & 1.558857 & 2.781167 & 0.924992 & 2.888529\\
\hline\hline
\end{tabular}
\end{table}

In the high-frequency regime, the absorption cross section oscillates around $\sgeo=\pi b^2_c$, and the oscillation is described by the photon-sphere approximation~\cite{Decanini:2011xi,Tang:2026mem}
\begin{equation}
\sigma_{\rm hf}=\pi b_c^2\left[1-8\pi\eta_c\,e^{-\pi\eta_c}\,{\rm sinc}(2\pi\omega b_c)\right],\qquad {\rm sinc}\,z=\frac{\sin z}{z},
\label{eq:sigmahf}
\end{equation}
where $\omega$ is the wave frequency and $\eta_c$ is listed in Table~\ref{tab:slices}. This eikonal approximation applies for $\omega b_c\gg1$ and is plotted from $\omega b_c=1$ for comparison. For scattering, the classical differential cross section of the primary branch is given by~\cite{Tang:2026mem}
\begin{equation}
\left.\frac{d\sigma}{d\Omega}\right|_{\rm cl}=\frac{b}{\sin\theta}\left|\frac{db}{d\theta}\right|,
\label{eq:classical}
\end{equation}
where $b(\theta)$ is the inverse of $\Theta(b)$, and orbits that wind around the black hole are omitted. Equation~\eqref{eq:classical} diverges as $\theta\to\pi$. Near the backward direction, the scattering peak is instead described by the semiclassical glory approximation~\cite{Matzner:1985rjn,Tang:2026mem}
\begin{equation}
\left.\frac{d\sigma}{d\Omega}\right|_{\rm g}\simeq2\pi\omega\,b_g^2\left|\frac{db}{d\theta}\right|_{\theta=\pi}J_0^2(\omega b_g\sin\theta),
\label{eq:glory}
\end{equation}
where $J_0$ is the Bessel function of the first kind of order zero. The glory peak is determined by $b_g$ and by $|db/d\theta|$ at $\theta=\pi$. Angles in the analytic formulas are in radians, whereas the plotted angular axes use degrees.

\section{Partial-wave approach}
\label{sec:probes}

\subsection{Wave equation and cross sections}
\label{sec:field}
Considering a scalar perturbation ($\phi=0+\Phi$) propagating around nEYM black holes leads to  
 a neutral massless  scalar equation  obeying
\begin{equation}
(\Box-\alpha R)\,\Phi=0,
\label{eq:kg}
\end{equation}
where $\alpha$ is the  scalar coupling constant, comparing with  $\xi$  the nonminimal curvature coupling constant. We consider $\alpha=0$, $1/6$ and $-1/6$, corresponding to the minimally coupled scalar, the conformal probe, and the negative coupling, respectively. We stress again that  the scalar field  $\Phi$ is neutral and is treated  as a propagating field on the bald  nEYM background.

\begin{figure}[!htbp]
\centering
\subfloat[\enspace $\ell=0$--$3$, $q=0.3$, $\zeta=0.25$]{
\includegraphics[width=0.47\textwidth]{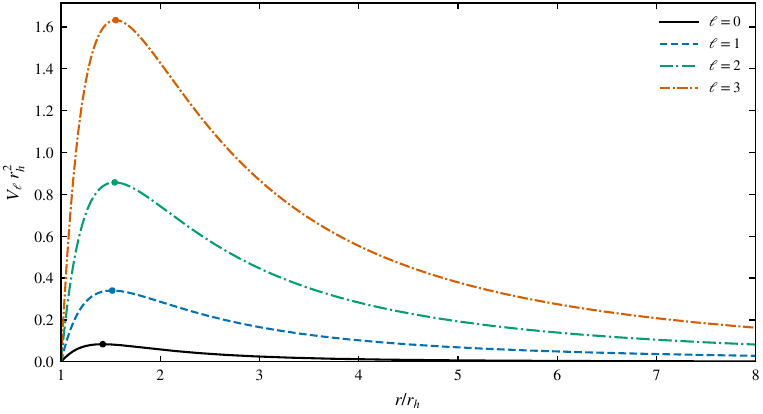}\label{fig:potentials:a}}
\par\medskip
\subfloat[\enspace slice~A, $q=0.5$]{
\includegraphics[width=0.47\textwidth]{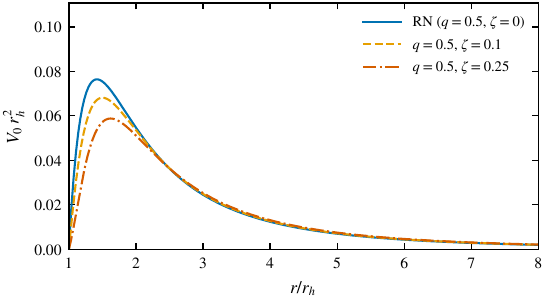}\label{fig:potentials:b}}
\hfill
\subfloat[\enspace slice~B, $\zeta=0.25$]{
\includegraphics[width=0.47\textwidth]{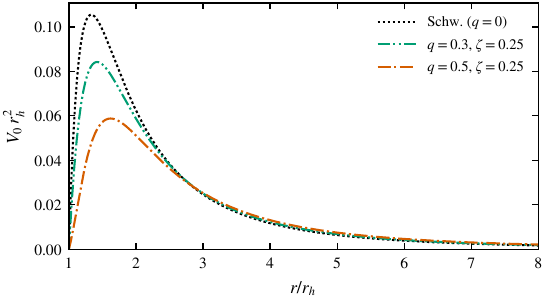}\label{fig:potentials:c}}
\caption{Effective potentials $V_\ell(r)$ with  $\alpha=0$, Eq.~\eqref{eq:radial}. These are functions of $r\in[r_h,8]$.  Panel (a) has $q=0.3$, $\zeta=0.25$ and $\ell=0$--$3$, with dots marking the barrier maxima. Panels (b) and (c) show $\ell=0$ along slices A and B, respectively, using the configurations of Table~\ref{tab:slices}.}\label{fig:potentials}
\end{figure}

With the standard separation and the tortoise coordinate
\begin{equation}
\Phi=e^{-i\omega t}\,Y_{\ell m}(\theta,\varphi)\,\frac{\psi_\ell(r)}{r},\qquad dr_*=\frac{dr}{f},
\label{eq:separation}
\end{equation}
the radial function satisfies a Schr\"odinger-type equation
\begin{equation}
\frac{d^2\psi_\ell}{dr_*^2}+\left[\omega^2-V_\ell(r)\right]\psi_\ell=0,\qquad
V_\ell(r)=f\left[\frac{f'}{r}+\frac{\ell(\ell+1)}{r^2}+\alpha R\right].
\label{eq:radial}
\end{equation}
In Figs.~\ref{fig:potentials:a}--\ref{fig:potentials:c}, we display  the effective potentials of the minimally coupled scalar $(\alpha=0)$, which are non-negative outside the horizon since $f'\ge0$. For large $\ell$, the potential maxima approach $r_c$ with height $\ell(\ell+1)/b_c^2$ relating  the high-frequency absorption to $b_c$. Furthermore, the negative exterior curvature lowers the potential barrier for $\alpha>0$ and raises it for $\alpha<0$, following from the last term of $\alpha fR$ in Eq.~\eqref{eq:radial}.

The boundary conditions are purely ingoing at the horizon and a superposition of incoming and outgoing waves at infinity as 
\begin{equation}
\psi_\ell\sim
\begin{cases}
A^{\rm tr}_\ell\,e^{-i\omega r_*}, & r_*\to-\infty,\\[2pt]
A^{\rm in}_\ell\,e^{-i\omega r_*}+A^{\rm out}_\ell\,e^{i\omega r_*}, & r_*\to+\infty .
\end{cases}
\label{eq:bc}
\end{equation}
From these amplitudes, the partial-wave $S$ matrix and the transmission probability are defined as
\begin{equation}
S_\ell=(-1)^{\ell+1}\frac{A^{\rm out}_\ell}{A^{\rm in}_\ell},\qquad \Gamma_\ell=1-|S_\ell|^2 .
\label{eq:Sgamma}
\end{equation}
The total absorption cross section and the differential scattering cross section are then given by
\begin{equation}
\begin{aligned}
\sabs&=\frac{\pi}{\omega^2}\sum_{\ell=0}^{\infty}(2\ell+1)\Gamma_\ell,\\
\frac{d\sigma}{d\Omega}&=\left|\frac{1}{2i\omega}\sum_{\ell=0}^{\infty}(2\ell+1)(S_\ell-1)P_\ell(\cos\theta)\right|^2,\\
\sigma_\ell&=\frac{\pi}{\omega^2}(2\ell+1)\Gamma_\ell.
\end{aligned}
\label{eq:cross}
\end{equation}
Here, $P_\ell$ is the Legendre polynomial of order $\ell$, and $\sigma_\ell$ is the partial absorption cross section. We denote the finite-frequency $s$-wave contribution by $\sigma_{\ell=0}(\omega)$ and the zero-frequency limit of the total cross section by $\sigma_0$. We numerically integrate Eq.~\eqref{eq:radial},   match with asymptotic ingoing and outgoing waves, and evaluate the scattering sum by series reduction~\cite{Yennie:1954zz,Dolan:2006vj}.

To compare two differential cross sections quantitatively, we use the norm and inner product
\begin{equation}
\|F\|^2=\int_{\theta_1}^{\theta_2}F(\theta)^2\sin\theta\,d\theta,\qquad \langle F,G\rangle=\int_{\theta_1}^{\theta_2}F\,G\,\sin\theta\,d\theta,
\label{eq:norms}
\end{equation}
with $(\theta_1,\theta_2)=(2\pi/9,\pi)$, corresponding to $(40^\circ,180^\circ)$, unless stated otherwise. For a differential cross section $F$ and a reference cross section $G$ at the same $\omega$, we define the full difference, the best-fit amplitude factor $k$, and the shape residual as
\begin{equation}
\frac{\|F-G\|}{\|G\|},\qquad k=\frac{\langle F,G\rangle}{\langle G,G\rangle},\qquad \frac{\|F-kG\|}{\|F\|}.
\label{eq:shape}
\end{equation}
The factor $k$ minimizes $\|F-kG\|$ and rescales the reference, and the shape residual is normalized by $\|F\|$. In the matched comparison, $F$ represents the nEYM while  $G$ denotes the RN cross section on the same matched line.

\subsection{Zero-frequency limit}
\label{sec:zerolimit}

At zero frequency, we write the spherically symmetric field as $\phi(x)=\psi_{\ell=0}(x)/x$  with its horizon value normalized to unity. Then, Eq.~\eqref{eq:radial} becomes
\begin{equation}
\left(x^2f\phi'\right)'=\alpha\,x^2R\,\phi,\qquad
\phi(1)=1,\qquad J(1)=0,\qquad J(x)\equiv x^2f\phi',
\label{eq:static}
\end{equation}
where the second boundary condition selects the solution that is regular at the horizon. We denote its asymptotic value at spatial infinity by $\phinf$. For $\alpha=0$, or for any $\alpha$ when $R\equiv0$, one has $\phi\equiv1$.

The zero-frequency absorption cross section follows from Higuchi's flux argument~\cite{Higuchi:2001si}. We consider a non-degenerate horizon on the stable branch connected to $\alpha=0$  with $\phinf>0$. For nEYM black holes,  this branch is defined as  $\alpha<\alpha_c$, where $\alpha_c$ is the first positive root to $\phinf(\alpha)=0$. Suppose that $\Psi_\omega$ has  unit-amplitude plane-wave asymptotics, including the long-range Coulomb phase. In the low-frequency limit, we assume
\begin{equation}
\Psi_\omega=\frac{\phi}{\phinf}+O(\omega),\qquad \omega\to0,
\label{eq:staticlimit}
\end{equation}
at fixed exterior radius and on the future horizon together with the far-region normalization of Eq.~(11) in Ref.~\cite{Higuchi:2001si}. Since $\alpha R$ is real, the Klein--Gordon current is conserved  and the horizon flux takes the form 
\begin{equation}
\sigma_0\equiv\lim_{\omega\to0}\sabs=\frac{A_h}{\phinf^2}.
\label{eq:sigma0}
\end{equation}
For $\alpha=0$, this reproduces a well-known result of $\sigma_0=A_h$ in~\cite{Das:1996we,Higuchi:2001si} and the Schwarzschild limit of Ref.~\cite{Unruh:1976fm}. Combining the zero-frequency and geometric capture cross sections, we may define
\begin{equation}
\varrho\equiv\frac{\sigma_0}{\sgeo}=\frac{4\rh^2}{\phinf^2\,b_c^2},
\label{eq:rho}
\end{equation}
which is invariant under a common rescaling of all lengths. Noting that  $\alpha R$ term does not enter the nEYM background, it leaves the characteristics and the null geodesics unchanged, and $\sgeo$ is independent of $\alpha$.

\section{Minimally coupled $(\alpha=0)$ absorption and scattering}
\label{sec:family}

\subsection{Absorption and scattering along the slices}
\label{sec:slices-absorption}

\begin{figure}[!htbp]
\centering
\subfloat[\enspace slice~A, $q=0.5$]{
\includegraphics[width=0.485\textwidth]{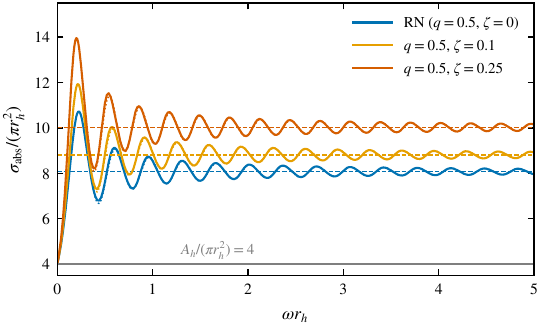}\label{fig:absorption-slices:a}}
\hfill
\subfloat[\enspace slice~B, $\zeta=0.25$]{
\includegraphics[width=0.485\textwidth]{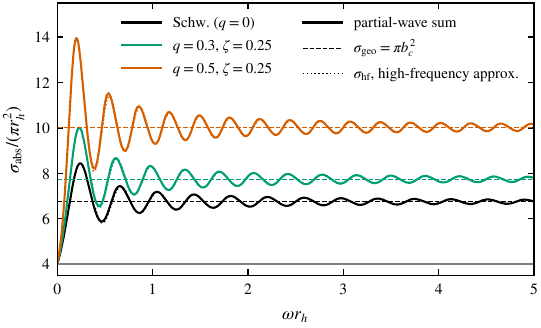}\label{fig:absorption-slices:b}}
\caption{Total absorption cross sections at $\alpha=0$ along slice A ($q=0.5$, $\zeta=0,0.1,0.25$) and slice B ($\zeta=0.25$, $q=0,0.3,0.5$). Dotted curves show Eq.~\eqref{eq:sigmahf}, and dashed lines mark $\sgeo$.}\label{fig:absorption-slices}
\end{figure}

In Fig.~\ref{fig:absorption-slices}, we present the total absorption cross section $\sabs/(\pi\rh^2)$ versus $\omega\rh$ at $\alpha=0$ along both slices. The numerical results exhibit the standard low- and high-frequency behaviors. The cross section tends to the horizon area as $\omega\to0$, corresponding to $\sabs/(\pi\rh^2)\to4$, rises to a first maximum and then oscillates with decreasing amplitude around $\sgeo=\pi b_c^2$. A larger $b_c$ yields a higher high-frequency plateau and a higher first maximum located at a lower frequency. For comparison, we include the photon-sphere approximation~\eqref{eq:sigmahf}~\cite{Tang:2026mem} for $\omega b_c\ge1$.

\begin{figure}[!htbp]
\centering
\subfloat[\enspace slice~A, $q=0.5$]{
\includegraphics[width=0.485\textwidth]{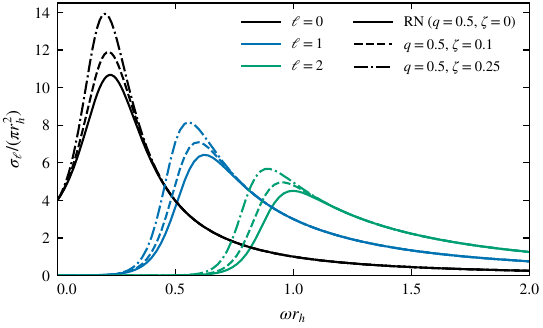}\label{fig:partial:a}}
\hfill
\subfloat[\enspace slice~B, $\zeta=0.25$]{
\includegraphics[width=0.485\textwidth]{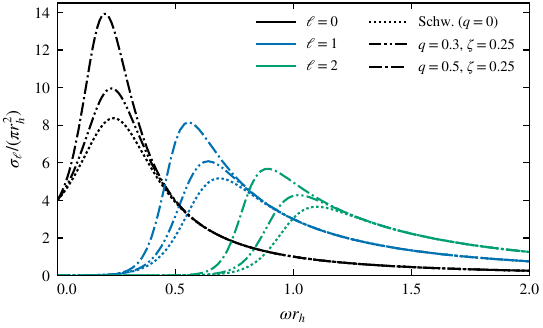}\label{fig:partial:b}}
\caption{Partial absorption cross sections for $\ell=0,1,2$ at $\alpha=0$, along slice A ($q=0.5$, $\zeta=0,0.1,0.25$) and slice B ($\zeta=0.25$, $q=0,0.3,0.5$).}\label{fig:partial}
\end{figure}

Next, Fig.~\ref{fig:partial} shows how the partial waves $\ell=0,1,2$ build up the total cross section for the same configurations. As $\omega\to0$, the cross section is entirely due to the s wave, $\sigma_{\ell=0}\to A_h$. The higher partial waves contribute successively once $\omega^2$ approaches the maxima of their potential barriers.

\begin{figure}[!htbp]
\centering
\subfloat[\enspace slice~A, $q=0.5$]{
\includegraphics[width=0.498\textwidth]{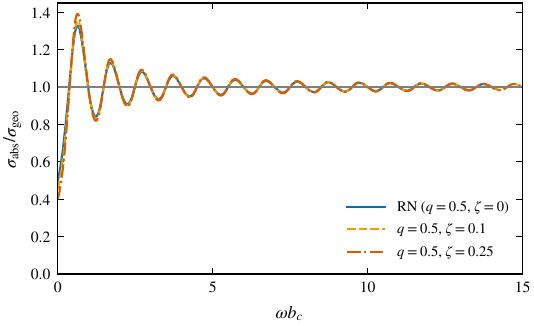}\label{fig:collapse:a}}
\hfill
\subfloat[\enspace slice~B, $\zeta=0.25$]{
\includegraphics[width=0.472\textwidth]{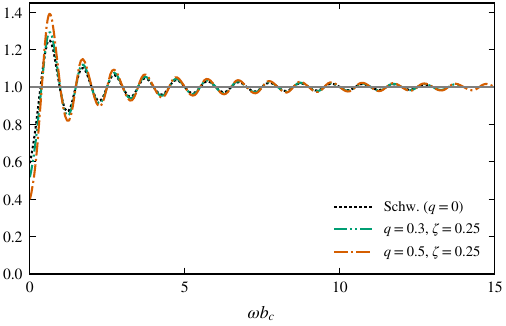}\label{fig:collapse:b}}
\caption{Absorption cross section $\sabs/\sgeo$ versus $\omega b_c$ at $\alpha=0$, along slice A ($q=0.5$, $\zeta=0,0.1,0.25$) and slice B ($\zeta=0.25$, $q=0,0.3,0.5$).}\label{fig:collapse}
\end{figure}

To compare the spectra at the same capture scale, we rescale the cross section by $\sgeo$ and the frequency by $\Omega_c$. As shown in Fig.~\ref{fig:collapse}, the curves $\sabs/\sgeo$ nearly coincide when plotted against $\omega b_c=\omega/\Omega_c$. This behavior follows from Eq.~\eqref{eq:sigmahf}, whose oscillatory term depends on the configuration through $\omega b_c$ and the weakly varying $\eta_c$ of Table~\ref{tab:slices}. The low-frequency limits differ because $A_h/\sgeo$ varies along the slices, while the finite-frequency differences are most visible in the first oscillations.

\begin{figure}[!htbp]
\centering
\includegraphics[width=0.62\textwidth]{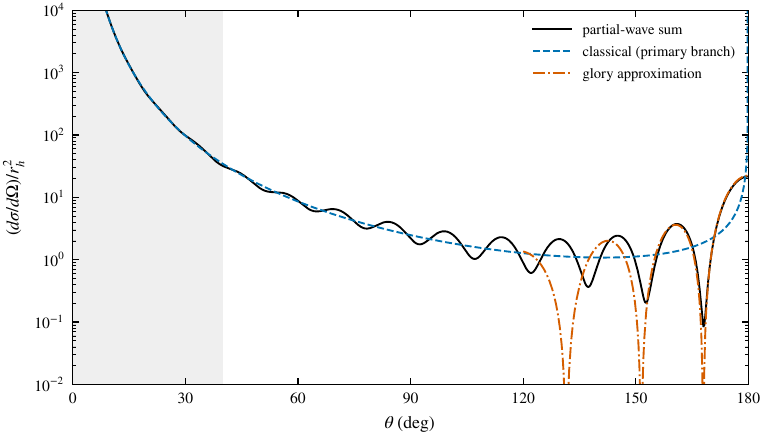}
\caption{Differential cross section $(d\sigma/d\Omega)/\rh^2$ for $q=0.3$, $\zeta=0.25$, $\alpha=0$ at $\omega\rh=4$, compared with the classical cross section~\eqref{eq:classical} and, for $\theta\ge120^\circ$, the glory approximation~\eqref{eq:glory}. Quantitative comparisons use $\theta\ge40^\circ$, to the right of the shaded region.}\label{fig:dcs-approx}
\end{figure}

For scattering picture, we first compare our partial-wave results with the classical cross section and the glory approximation of Sec.~\ref{sec:geodesics} for one slice configuration. As shown in Fig.~\ref{fig:dcs-approx}, the partial-wave cross section oscillates around the classical cross section~\eqref{eq:classical}, which reproduces its average behavior. The median ratio of the classical to the partial-wave cross section is $0.955$ over $40^\circ\le\theta<180^\circ$, where $\theta=\pi$ is excluded because Eq.~\eqref{eq:classical} diverges there. Over $170^\circ\le\theta\le180^\circ$, the glory approximation~\eqref{eq:glory} deviates from the partial-wave sum by $3.4\%$ in the norm~\eqref{eq:norms}.

\begin{figure}[!htbp]
\centering
\subfloat[\enspace slice~A, $q=0.5$]{
\includegraphics[width=0.485\textwidth]{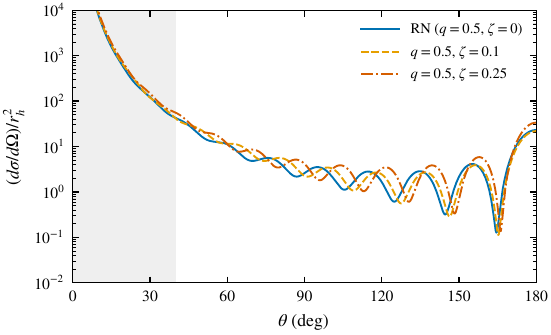}\label{fig:dcs-slices:a}}
\hfill
\subfloat[\enspace slice~B, $\zeta=0.25$]{
\includegraphics[width=0.485\textwidth]{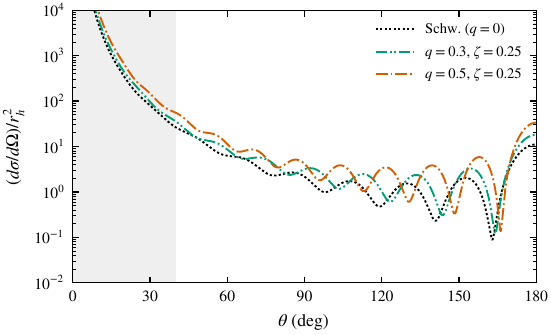}\label{fig:dcs-slices:b}}
\caption{Differential cross section $(d\sigma/d\Omega)/\rh^2$ at $\omega\rh=3$ and $\alpha=0$, along slice A ($q=0.5$, $\zeta=0,0.1,0.25$) and slice B ($\zeta=0.25$, $q=0,0.3,0.5$), with shading as in Fig.~\ref{fig:dcs-approx}.}\label{fig:dcs-slices}
\end{figure}

We then compare the slice configurations at $\omega\rh=3$ in Fig.~\ref{fig:dcs-slices}. The backward value $d\sigma/d\Omega(\theta=\pi)$ is smallest for the Schwarzschild configuration, which has the smallest $b_g$ in Table~\ref{tab:slices}, and largest for the configuration with the largest $b_g$. Along these slices, the angular differences reflect the variation of $b_g$ together with changes in the exterior geometry and the effective potential.

\subsection{Comparison with RN black holes at matched impact parameters}
\label{sec:matched}

Based on the geodesic scales, we compare nEYM and RN black holes along two one-parameter lines, each of which fixes $\rh$ and one additional geometric scale. On the $b_c$ line, used for absorption, we fix $b_c=3\,\rh$. Since the capture scale determines the high-frequency absorption, this choice fixes the common high-frequency limit. On the $b_g$ line, used for scattering, we fix $b_g=3\,\rh$, Eq.~\eqref{eq:deflection}, which in the glory approximation~\cite{Matzner:1985rjn} determines the angular width of the backward glory peak. Each line is parametrized by $\zeta$, and $q$ is fixed by the matching condition. We consider $\zeta=0.01$, $0.1$, $0.25$, $0.5$ and $1$, corresponding to horizon radii $\rh\ge\sqrt\xi$. The RN members ($\zeta=0$) have $q=0.6216$ and $0.5203$ on the two lines, respectively, and provide the reference for each comparison.

\begin{figure}[!htbp]
\centering
\subfloat[\enspace absorption, $b_c=3\rh$ line]{
\includegraphics[width=0.478\textwidth]{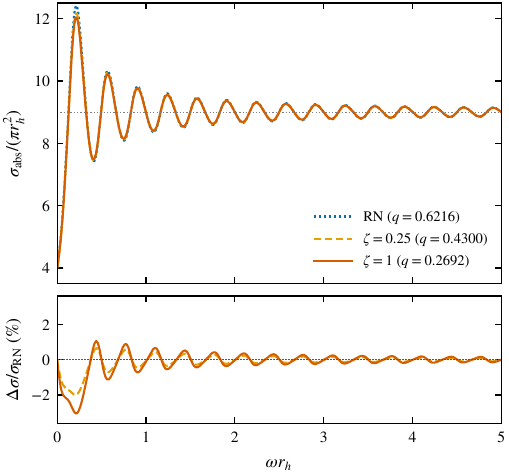}\label{fig:matched:a}}
\hfill
\subfloat[\enspace scattering at $\omega\rh=2$, $b_g=3\rh$ line]{
\includegraphics[width=0.492\textwidth]{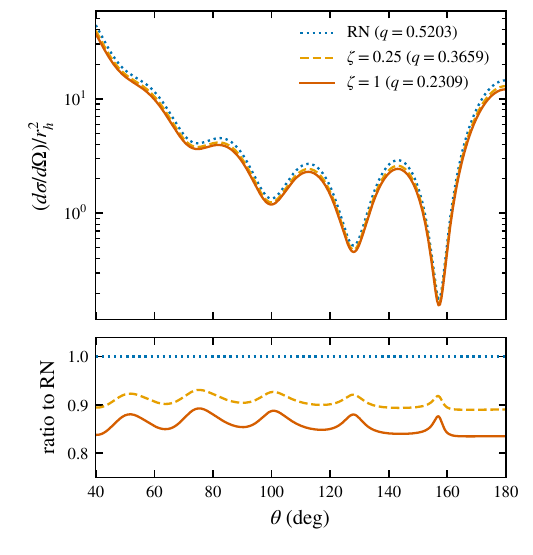}\label{fig:matched:b}}
\caption{Matched absorption and scattering at $\alpha=0$. Panel (a) fixes $b_c=3\rh$, and panel (b) fixes $b_g=3\rh$ at $\omega\rh=2$. Blue dotted curves denote the RN references, while orange dashed curves denote $\zeta=0.25$, and red solid curves denote $\zeta=1$ for nEYM black holes. The RN charges are $q=0.6216$ in (a) and $0.5203$ in (b). In (a), the lower panel gives the percentage difference from RN at equal $\omega\rh$, and the grey horizontal dotted line in the upper panel marks $\sgeo/(\pi\rh^2)=9$. In (b), the lower panel gives the ratio to RN.}\label{fig:matched}
\end{figure}

Figure~\ref{fig:matched:a} shows that, for the minimally coupled scalar, matching $\rh$ and $b_c$ leaves a small residual difference in the absorption cross section. The relative difference $(\sigma_{\rm nEYM}-\sigma_{\rm RN})/\sigma_{\rm RN}$ at equal $\omega\rh$ is largest near $\omega\rh\simeq0.2$, where it reaches $3.03\%$ at $\zeta=1$. It remains below one percent for $1\le\omega\rh\le5$, and its mean over the lowest frequencies nearly vanishes, consistent with $\sigma_0=A_h$ for both black holes. The absorption results are checked by increasing the partial-wave cutoff and matching radius, and by comparing the transmission probabilities from the conserved flux and $1-|S_\ell|^2$.

Figure~\ref{fig:matched:b} shows that matching $b_g$ brings the differential cross sections of the minimally coupled scalar into close agreement in angular shape, while their absolute magnitudes still differ. Table~\ref{tab:matched-scattering} quantifies this in the norm~\eqref{eq:norms}. The full difference~\eqref{eq:shape} from the RN reference is $8.7\%$--$14.6\%$. After a single best-fit amplitude factor is removed, the shape residual is $0.26\%$--$1.81\%$, largest at $\omega\rh=2$ and smaller at the two lower frequencies of the table. For these angular comparisons, we use an asymptotic inverse-radius basis and three series reductions. Varying the cutoff, matching radius and reduction order confirms convergence. Matching a single impact parameter therefore aligns the leading capture or glory scale but leaves finite-frequency differences in the wave response.

\begin{table}[!htbp]
\caption{Differential-scattering differences from RN at $\alpha=0$ on the $b_g=3\rh$ line, over $40^\circ\le\theta\le180^\circ$. The full difference, amplitude factor $k$ and shape residual are defined in Eq.~\eqref{eq:shape}.}
\label{tab:matched-scattering}
\centering
\small
\setlength{\tabcolsep}{6pt}%
\begin{tabular}{ccccc}
\hline\hline
$\zeta$ & $\omega\rh$ & full & $k$ & shape\\
\hline
0.25 & 0.5 & $8.8\%$ & 0.912 & $0.26\%$\\
0.25 & 1.0 & $8.7\%$ & 0.914 & $0.28\%$\\
0.25 & 2.0 & $9.5\%$ & 0.906 & $1.17\%$\\
1.00 & 0.5 & $13.6\%$ & 0.864 & $0.45\%$\\
1.00 & 1.0 & $13.4\%$ & 0.866 & $0.41\%$\\
1.00 & 2.0 & $14.6\%$ & 0.855 & $1.81\%$\\
\hline\hline
\end{tabular}
\end{table}

\section{Zero-frequency absorption and comparison of $\alpha\not=0$ with regular black holes}
\label{sec:zero} 

\subsection{Sign and size of the nEYM response}
\label{sec:zero-sign}

We now examine  the zero-frequency response of the curvature-coupled scalar. The negative exterior curvature in Eq.~\eqref{eq:Rneg} fixes the sign of this response through the static equation~\eqref{eq:static}. Integrating outward from the horizon, we find that $\phi$ decreases monotonically and $0<\phinf<1$ for $0<\alpha<\alpha_c$, whereas $\phi$ increases and $\phinf>1$ for $\alpha<0$, with $d\phinf/d\alpha<0$ on $(-\infty,\alpha_c)$. Therefore, Eq.~\eqref{eq:sigma0} gives $\sigma_0>A_h$ for positive coupling and $\sigma_0<A_h$ for negative coupling on this branch. For $a>0$, the first root to $\phinf(\alpha_c)=0$ corresponds to the zero-mode threshold~\cite{Herdeiro:2019yjy}: the $\ell=0$ mode has no exponentially growing mode below $\alpha_c$ and develops an unstable mode above it.

To estimate the magnitude of the response, we expand the static solution to first order in $\alpha$, giving
\begin{equation}
\begin{aligned}
\phinf&=1+\alpha I+O(\alpha^2),\\
I&=\int_1^\infty\frac{J_1(x)}{x^2f(x)}\,dx,\qquad J_1(x)=\int_1^xs^2R(s)\,ds.
\end{aligned}
\label{eq:I}
\end{equation}
Here $I<0$ whenever $a>0$. The monotonicity of $\phi$ converts the linear estimate into a two-sided envelope valid on the whole stable branch,
\begin{equation}
1-\alpha|I|\;\le\;\phinf(\alpha)\;\le\;e^{-\alpha|I|}\qquad(\alpha<\alpha_c).
\label{eq:envelope}
\end{equation}
For $0<\alpha<\alpha_c$, $\phinf\le\phi(s)\le1$, and integration of Eq.~\eqref{eq:static} gives the lower bound. Since $\phi(s)\ge\phi(x)$ for $s\le x$, dividing the integrated equation by $x^2f\phi(x)$ and integrating gives $\ln\phinf\le\alpha I$. For $\alpha<0$, $1\le\phi(s)\le\phi(x)$ reverses the ordering inside the curvature integral and gives the same two bounds for arbitrary $|\alpha I|$. In addition, the envelope~\eqref{eq:envelope} gives $\alpha_c\ge1/|I|$.

A uniform bound over the entire non-extremal domain follows from
\begin{equation}
\begin{aligned}
x^2f&\ge(x-1)^2,\qquad 0\le-x^2R\le\frac98,\\
\int_1^\infty x^2f\,w'^2\,dx
&\ge\frac14\int_1^\infty w^2\,dx
\ge\frac{2}{9}\int_1^\infty(-x^2R)w^2\,dx,
\end{aligned}
\label{eq:stabilitybound}
\end{equation}
where the first integral inequality is Hardy's inequality for smooth $w$ with compact support in $(1,\infty)$. The first pointwise bound follows by multiplying by $x^4+a$ and expanding in $y=x-1$: the coefficients of $y,\ldots,y^5$ are $\delta$, $2a+4\delta$, $8a+6\delta$, $7a+4\delta$ and $2a+\delta$, all non-negative. For the curvature bound, we put $b=a/x^4$, $v=u/x^2$ and $t=(1+u+a)/x$. Since $f\ge0$ implies $t\le1+b+v$ and $0\le b\le1/3$, Eq.~\eqref{eq:ricci} gives
\begin{equation}
-x^2R=\frac{4b[t(3-5b)+v(-5+3b)]}{(1+b)^3}
\le\frac{4b(3-5b)}{(1+b)^2}\le\frac98,
\label{eq:curvaturebound}
\end{equation}
where the last bound follows from $9(1+b)^2-32b(3-5b)=(13b-3)^2$.

\begin{figure}[!htbp]
\centering
\includegraphics[width=0.62\textwidth]{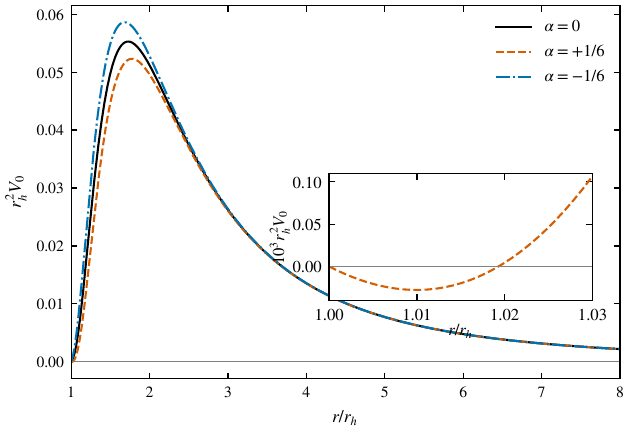}
\caption{Effective potential $V_0(r)$ for $\alpha=0,\pm1/6$ at $q=0.35$, $\zeta=1$ and $\delta=0.1425$. The inset resolves the negative well of the conformal probe near the horizon, for which the global stability bound gives $\alpha_c\ge2/9>1/6$.}\label{fig:potential-coupling}
\end{figure}

Combining Eq.~\eqref{eq:stabilitybound} with the variational characterization of the first static threshold, we obtain a bound of $\alpha_c\ge2/9>1/6$, so the conformal coupling lies on the stable branch throughout the nEYM domain. Figure~\ref{fig:potential-coupling} illustrates this result at $q=0.35$, $\zeta=1$ and $\delta=0.1425$. The conformal probe has a negative $V_0$ near the horizon, while the integrated bound~\eqref{eq:stabilitybound} keeps the radial operator non-negative. Thus, the shallow negative well supports no unstable bound state. The non-negative centrifugal term extends this stability result to higher multipoles.

\begin{figure}[!htbp]
\centering
\subfloat[\enspace $b_c=3\rh$ line, RN reference $q=0.6216$]{
\includegraphics[width=0.458\textwidth]{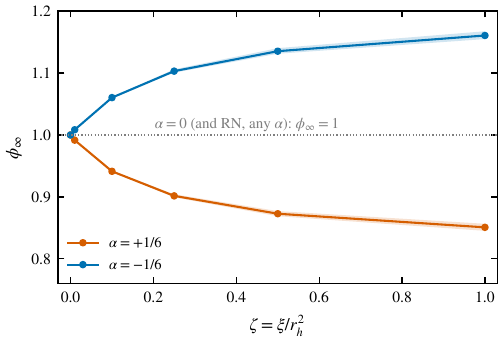}\label{fig:phiinf:a}}
\hfill
\subfloat[\enspace $b_g=3\rh$ line, RN reference $q=0.5203$]{
\includegraphics[width=0.512\textwidth]{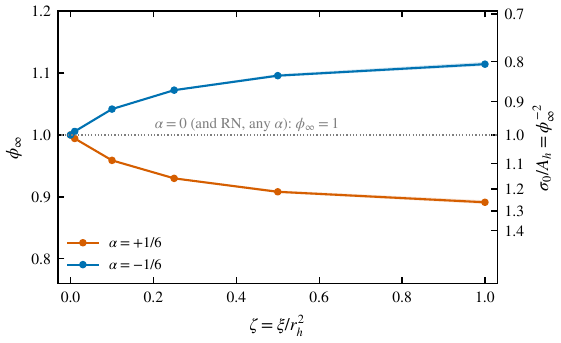}\label{fig:phiinf:b}}
\caption{Asymptotic scalar $\phinf$ of the horizon-normalized static solution, Eq.~\eqref{eq:static}, versus $\zeta$ at $\alpha=\pm1/6$ on the two matched lines. The gray  horizontal dotted line marks $\phinf=1$, which holds for minimal coupling $\alpha=0$ and for RN black holes at any $\alpha$. Shaded bands are the envelope~\eqref{eq:envelope} for both signs of the coupling, joined linearly between the computed values of $\zeta$. The right axis of Fig.~\ref{fig:phiinf:b} gives $\sigma_0/A_h=\phinf^{-2}$, Eq.~\eqref{eq:sigma0}.}\label{fig:phiinf}
\end{figure}

Figure~\ref{fig:phiinf} and Tables~\ref{tab:zero-bc} and \ref{tab:zero-bg} show the  scalar response along the two matched lines. We integrate Eq.~\eqref{eq:static} from the horizon and take the large-$x$ limit to obtain the asymptotic scalar $\phinf$. For six $\zeta=1$ cases, an independent Chebyshev calculation in $z=1/x$ agrees with the integrations to a maximum relative difference of $1.1\times10^{-10}$. The numerical values follow the envelope~\eqref{eq:envelope}, with the positive and negative couplings placing $\phinf$ below and above unity, respectively. Each tabulated ratio $\varrho$ uses the configuration's own $b_c$. Along the $b_g$ line, $b_c/\rh$ varies from $2.8641$ to $2.8867$. Bold entries lie above the RN band derived in Sec.~\ref{sec:band}.

At $\zeta=1$ on the $b_c$ line, the conformal probe increases $\sigma_0/A_h$ to $1.38$, and the negative coupling reduces it to $0.742$. For small $a$ at fixed $u<1$, the integral is linear in the coupling product,
\begin{equation}
I=a\,I_1(u)+O(a^2).
\label{eq:smalla}
\end{equation}
The values in Tables~\ref{tab:zero-bc} and \ref{tab:zero-bg} give a nearly constant ratio $I/a$ along the matched lines. The leading response is therefore proportional to $a=2\zeta q^2$ in this limit. More generally, its size is set by $I$, and the response requires both the nonminimal curvature coupling $\zeta$ and the magnetic charge $q$.

\begin{table}[!htbp]
\caption{Zero-frequency response of nEYM black holes on the $b_c=3\rh$ line ($\rh=1$). Bold entries lie above the RN band.}
\label{tab:zero-bc}
\centering
\small
\setlength{\tabcolsep}{4pt}%
\begin{tabular}{cccccccc}
\hline\hline
$\zeta$ & $q$ & $a$ & $\delta$ & $I$ & $\phinf(-1/6)$ & $\phinf(+1/6)$ & $\varrho(+1/6)$\\
\hline
0 (RN) & 0.621609 & 0.00000 & 0.6136 & $\phantom{-}0.000000$ & 1.000000 & 1.000000 & 0.444444\\
0.01 & 0.608344 & 0.00740 & 0.6077 & $-0.050308$ & 1.008400 & 0.991631 & 0.451978\\
0.10 & 0.518342 & 0.05374 & 0.5701 & $-0.357085$ & 1.060319 & 0.941282 & 0.501624\\
0.25 & 0.429978 & 0.09244 & 0.5378 & $-0.604132$ & 1.103055 & 0.901631 & 0.546713\\
0.50 & 0.349012 & 0.12181 & 0.5128 & $-0.787112$ & 1.135285 & 0.872807 & 0.583420\\
1.00 & 0.269188 & 0.14492 & 0.4928 & $-0.928942$ & 1.160625 & 0.850796 & \textbf{0.613998}\\
\hline\hline
\end{tabular}
\end{table}

\begin{table}[!htbp]
\caption{Zero-frequency response of nEYM black holes on the $b_g=3\rh$ line ($\rh=1$). Bold entries lie above the RN band.}
\label{tab:zero-bg}
\centering
\small
\setlength{\tabcolsep}{4pt}%
\begin{tabular}{cccccccc}
\hline\hline
$\zeta$ & $q$ & $a$ & $\delta$ & $I$ & $\phinf(-1/6)$ & $\phinf(+1/6)$ & $\varrho(+1/6)$\\
\hline
0 (RN) & 0.520334 & 0.00000 & 0.7293 & $\phantom{-}0.000000$ & 1.000000 & 1.000000 & 0.487628\\
0.01 & 0.509967 & 0.00520 & 0.7243 & $-0.034220$ & 1.005710 & 0.994304 & 0.492802\\
0.10 & 0.438236 & 0.03841 & 0.6927 & $-0.248465$ & 1.041784 & 0.958960 & 0.526999\\
0.25 & 0.365882 & 0.06693 & 0.6653 & $-0.427201$ & 1.072327 & 0.929911 & 0.558085\\
0.50 & 0.298336 & 0.08900 & 0.6440 & $-0.562557$ & 1.095743 & 0.908189 & 0.583315\\
1.00 & 0.230879 & 0.10661 & 0.6269 & $-0.668907$ & 1.114324 & 0.891294 & \textbf{0.604233}\\
\hline\hline
\end{tabular}
\end{table}

\subsection{The RN band and out-of-band configurations}
\label{sec:band}

The ratio $\varrho$ allows the two asymptotic cross sections to compare  with the entire nondegenerate  RN family whose metric function is  $f=1-2M/r+Q^2/r^2$ with $|Q|<M$ and outer horizon  $r_+$. Since $R\equiv0$ for this geometry, $\sigma_0=A_h$ for any $\alpha$. Writing $u_{\rm RN}=Q^2/r_+^2$ and $x_c=r_c/r_+$, we obtain from Eq.~\eqref{eq:photonsphere}
\begin{equation}
x_c=\frac{3(1+u_{\rm RN})+\sqrt{9(1+u_{\rm RN})^2-32u_{\rm RN}}}{4},
\qquad
\frac{b_c^2}{r_+^2}=\frac{3x_c^4}{x_c^2-u_{\rm RN}}.
\label{eq:RNcapture}
\end{equation}
Thus, $b_c/r_+$ increases from $3\sqrt3/2$ to $4$ as $u_{\rm RN}$ increases from $0$ to $1$, and
\begin{equation}
\frac14<\varrho_{\rm RN}=\frac{4r_+^2}{b_c^2}\le\frac{16}{27},
\label{eq:band}
\end{equation}
where the upper bound is attained by the Schwarzschild black hole and the lower bound corresponds to the extremal limit when taking after the limit of $\omega\to0$. We refer to this interval as the RN band. A common rescaling of $M$, $Q$ and $r_+$ multiplies both cross sections by the same factor and leaves $\varrho$ unchanged. Therefore, a pair $(\sigma_0,\sgeo)$ whose ratio lies outside this band distinguishes the geometry from every nondegenerate RN black hole for the same neutral massless probe. For a ratio inside the band, the RN charge-to-mass ratio fixes $\varrho$, and the overall scale then fixes the two cross sections.

A ratio of the high- to low-frequency absorption cross sections was previously used to compare charged black holes~\cite{Li:2021jzn}, and a mass-independent ratio with an allowed interval for each metric has been proposed for the separation between adjacent photon rings~\cite{Aratore:2024bro}. The charge term used in Ref.~\cite{Li:2021jzn} differs from the ordinary RN metric, for which the interval is given by Eq.~\eqref{eq:band}. The upper edge also holds for a wider class. For static, spherically symmetric and  asymptotically flat black holes whose matter has energy density $\rho\ge0$ and radial pressure $p_r$ with $\rho+p_r\ge0$, conditions implied by the weak energy condition, one has an important bound of $b_c\ge(3\sqrt3/2)\,r_h$~\cite{Hod:2026jtr}. With $\sigma_0=A_h$, any minimally coupled probe therefore satisfies $\varrho\le16/27$ throughout that class, whereas the lower bound  $1/4$ is specific to RN black holes. The $\alpha R$ probe can exceed this upper bound because it modifies $\sigma_0$ through $\phinf$ at fixed geometry.

\begin{figure}[!htbp]
\centering
\includegraphics[width=0.62\textwidth]{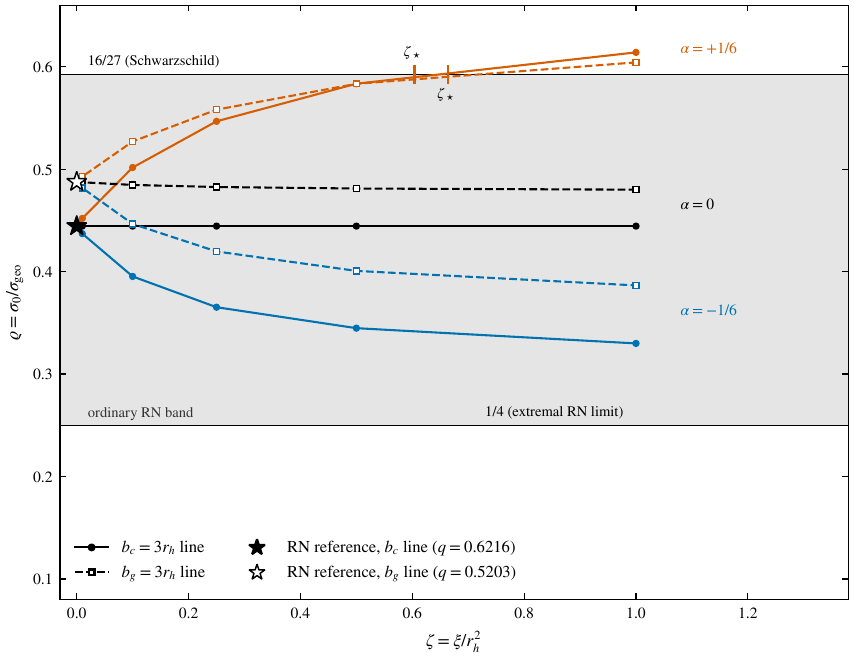}
\caption{Zero-frequency ratio $\varrho=\sigma_0/\sgeo$, Eq.~\eqref{eq:rho}, versus $\zeta$ at $\alpha=+1/6$, $0$, and $-1/6$ on the two matched lines, with each configuration using its own $b_c$. The gray band corresponds to  the RN band~\eqref{eq:band}. Stars mark the RN references, filled for the $b_c$ line and open for the $b_g$ line. Vertical ticks mark the crossings of $16/27$ at $\alpha=1/6$, and lines join the computed points.}\label{fig:rho}
\end{figure}

For the two matched lines, Fig.~\ref{fig:rho} shows that the minimally coupled configurations lie inside the RN band. In particular, $\varrho=4/9$ along the $b_c$ line, where both $A_h$ and $b_c$ are fixed. The conformal probe increases $\varrho$ at all five nonzero values of $\zeta$. At $\zeta=1$, the values in Tables~\ref{tab:zero-bc} and \ref{tab:zero-bg} exceed the upper edge by $0.0214$ and $0.0116$, respectively, so these configurations are distinguished from the full non-extremal RN family. To exclude an RN match above the upper edge, the same low-frequency assumption for the s wave alone suffices, since $\sigma_{\rm abs}\ge\sigma_{\ell=0}$.

For $a>0$ and at fixed geometry, $\phinf$ is strictly decreasing in $\alpha$, and a configuration with $\varrho(0)<16/27$ crosses the upper band edge at a unique $\alpha_{\rm hi}\in(0,\alpha_c)$. Equation~\eqref{eq:envelope} brackets $\alpha_{\rm hi}$ as
\begin{equation}
\frac{1-\phi_\star}{|I|}\;\le\;\alpha_{\rm hi}\;\le\;\frac{\ln(1/\phi_\star)}{|I|},\qquad \phi_\star=\frac{3\sqrt3\,\rh}{2b_c},
\label{eq:alphahi}
\end{equation}
where $\phi_\star$ is the value of $\phinf$ at which $\varrho=16/27$. At $\zeta=1$, the computed thresholds listed in Tables~\ref{tab:other-bc} and \ref{tab:other-bg} lie within these brackets and slightly below the conformal value on both lines.

We next extend this comparison to the parameter plane. The boundary $\varrho(1/6)=16/27$ over $\delta\ge0.01$ is shown in Fig.~\ref{fig:domain}. At fixed $\zeta$, the small-charge expansion gives
\begin{equation}
\varrho(\alpha)-\frac{16}{27}
=\frac{16}{2187}\left(2025\alpha\zeta-260\zeta-54\right)u+O(u^2).
\label{eq:smallcharge}
\end{equation}
At $\alpha=1/6$, the coefficient changes sign at $\zeta_0=108/155$, where the boundary approaches the axis $q^2=0$. It extends to larger $\zeta$, turns back at $\zeta\simeq0.706$, and then proceeds to smaller $\zeta$ until it reaches the near-extremal boundary of the scanned domain. Configurations with $q^2>0$ on the side of the curve away from the axis $\zeta=0$ lie above the band, and the same holds for the configurations examined with $\zeta>0.706$ and $q^2>0$. Near the Schwarzschild end, the region thus requires $\zeta>\zeta_0$, that is, a horizon radius below $\sqrt{155/108}\,\sqrt\xi\simeq1.20\sqrt\xi$, and it reaches the axis $q^2=0$, where $\varrho=16/27$, only in the limit. The two matched lines enter the upper-edge region at $\zeta_\star\simeq0.6038$ and $0.6635$, respectively, as marked in Fig.~\ref{fig:rho}. Extending the static calculation to $\zeta=5$, we find that both lines remain above $16/27$ at all computed points with $\zeta\ge0.75$.

For the negative coupling, the dotted curve $\varrho(-1/6)=1/4$ in Fig.~\ref{fig:domain} marks the lower edge of the RN band. Configurations with $\varrho<1/4$ lie on the side towards extremality and also have a pair of cross sections outside the RN range. Both matched lines remain above this edge at the computed points up to $\zeta=5$, so the lower-edge crossing occurs closer to extremality than the matched examples.

\subsection{Other regular black holes}
\label{sec:other}

We are in a position to compare the nEYM response with three regular-black-hole families: the Hayward~\cite{Hayward:2005gi}, Bardeen~\cite{Bardeen:1968} and Frolov~\cite{Frolov:2016pav} black holes. With lengths in units of $\rh$ and the dimensionless mass $m=M/\rh$ of each family fixed by $f(1)=0$, their metric functions are given by 
\begin{equation}
\begin{aligned}
f_{\rm H}(x)&=1-\frac{2mx^2}{x^3+2ml^2},\\
f_{\rm B}(x)&=1-\frac{2mx^2}{(x^2+g_{\rm B}^2)^{3/2}},\\
f_{\rm F}(x)&=1-\frac{x^2(2mx-q^2)}{x^4+(2mx+q^2)l^2},
\end{aligned}
\label{eq:othermetrics}
\end{equation}
where $l$ is the regularizing parameter of the Hayward and Frolov metrics, $g_{\rm B}$ is the Bardeen parameter, and $q$ is the Frolov charge parameter, all in units of $\rh$. The function $f_{\rm F}$ is written in the form of Ref.~\cite{Tang:2026mem}. The Frolov metric reduces to the RN metric for $l=0$ and to the Hayward metric for $q=0$.

Using these metrics, we impose the same $b_c$ and $b_g$ matching conditions as for nEYM black holes. Tables~\ref{tab:other-bc} and \ref{tab:other-bg} give the configurations on the two lines, respectively. On each line, the Hayward parameter $l$ and the Bardeen parameter $g_{\rm B}$ are fixed by the matching condition. For the Frolov family, we fix $l$ at the value quoted in Fig.~11 of Ref.~\cite{Tang:2026mem} or at a fraction of the matched Hayward value $l_{\rm H}$, and then solve for $q$.

The third column gives the remaining geodesic scale, $b_g$ on the $b_c$ line and $b_c$ on the $b_g$ line, while $\varrho$ uses each configuration's own $b_c$. We denote the distance from the upper RN band edge by $\Delta\varrho=\varrho(+1/6)-16/27$, with bold entries marking positive values. All twelve comparison configurations are non-extremal, possess a single photon sphere and have $R<0$ throughout the exterior. Thus, the envelope~\eqref{eq:envelope} and the threshold bracket~\eqref{eq:alphahi} apply to these configurations.

\begin{table}[!htbp]
\caption{Zero-frequency response of three regular black holes on the $b_c=3\rh$ line ($\rh=1$), with nEYM at $\zeta=1$ for comparison. Bold entries lie above the RN band.}
\label{tab:other-bc}
\centering
\small
\setlength{\tabcolsep}{4pt}%
\resizebox{\linewidth}{!}{%
\begin{tabular}{lcccccccc}
\hline\hline
model & parameters & $b_g$ & $I$ & $\varrho(-1/6)$ & $\varrho(+1/6)$ & $\Delta\varrho$ & $\alpha_{\rm hi}$ & $\alpha_{\rm hi}|I|$\\
\hline
nEYM ($\zeta=1$) & $q=0.269188$ & 3.123839 & $-0.928942$ & 0.329939 & \textbf{0.613998} & $+0.0214$ & 0.1491 & 0.138\\
Hayward & $l=0.410656$ & 3.130119 & $-0.617410$ & 0.363645 & 0.549103 & $-0.0435$ & 0.2245 & 0.139\\
Bardeen & $g_{\rm B}=0.406300$ & 3.149352 & $-0.228478$ & 0.412139 & 0.479960 & $-0.1126$ & 0.6077 & 0.139\\
Frolov~\cite{Tang:2026mem} & $(0.284600,\,0.400380)$ & 3.141833 & $-0.415049$ & 0.387959 & 0.511709 & $-0.0809$ & 0.3337 & 0.138\\
Frolov ($3l_{\rm H}/4$) & $(0.307992,\,0.361286)$ & 3.139371 & $-0.459194$ & 0.382490 & 0.519592 & $-0.0730$ & 0.3016 & 0.139\\
Frolov ($l_{\rm H}/2$) & $(0.205328,\,0.505822)$ & 3.150623 & $-0.255986$ & 0.408481 & 0.484511 & $-0.1081$ & 0.5407 & 0.138\\
Frolov ($l_{\rm H}/4$) & $(0.102664,\,0.592052)$ & 3.160724 & $-0.074534$ & 0.433574 & 0.455663 & $-0.1369$ & 1.8557 & 0.138\\
\hline\hline
\end{tabular}}
\end{table}

\begin{table}[!htbp]
\caption{Zero-frequency response of three regular black holes on the $b_g=3\rh$ line ($\rh=1$), with nEYM at $\zeta=1$ for comparison. Bold entries lie above the RN band.}
\label{tab:other-bg}
\centering
\small
\setlength{\tabcolsep}{4pt}%
\resizebox{\linewidth}{!}{%
\begin{tabular}{lcccccccc}
\hline\hline
model & parameters & $b_c$ & $I$ & $\varrho(-1/6)$ & $\varrho(+1/6)$ & $\Delta\varrho$ & $\alpha_{\rm hi}$ & $\alpha_{\rm hi}|I|$\\
\hline
nEYM ($\zeta=1$) & $q=0.230879$ & 2.886734 & $-0.668907$ & 0.386566 & \textbf{0.604233} & $+0.0116$ & 0.1530 & 0.102\\
Hayward & $l=0.357888$ & 2.882948 & $-0.469550$ & 0.412832 & 0.564708 & $-0.0279$ & 0.2155 & 0.101\\
Bardeen & $g_{\rm B}=0.341779$ & 2.872560 & $-0.192279$ & 0.454892 & 0.517112 & $-0.0755$ & 0.5092 & 0.098\\
Frolov~\cite{Tang:2026mem} & $(0.233600,\,0.366181)$ & 2.874687 & $-0.267510$ & 0.443213 & 0.529765 & $-0.0628$ & 0.3679 & 0.098\\
Frolov ($3l_{\rm H}/4$) & $(0.268416,\,0.312968)$ & 2.877124 & $-0.328350$ & 0.433804 & 0.540003 & $-0.0526$ & 0.3022 & 0.099\\
Frolov ($l_{\rm H}/2$) & $(0.178944,\,0.430916)$ & 2.870942 & $-0.173237$ & 0.458277 & 0.514388 & $-0.0782$ & 0.5608 & 0.097\\
Frolov ($l_{\rm H}/4$) & $(0.089472,\,0.497999)$ & 2.866002 & $-0.048425$ & 0.479195 & 0.494918 & $-0.0977$ & 1.9720 & 0.095\\
\hline\hline
\end{tabular}}
\end{table}

\begin{figure}[!htbp]
\centering
\subfloat[\enspace $b_c=3\rh$ line]{
\includegraphics[width=0.485\textwidth]{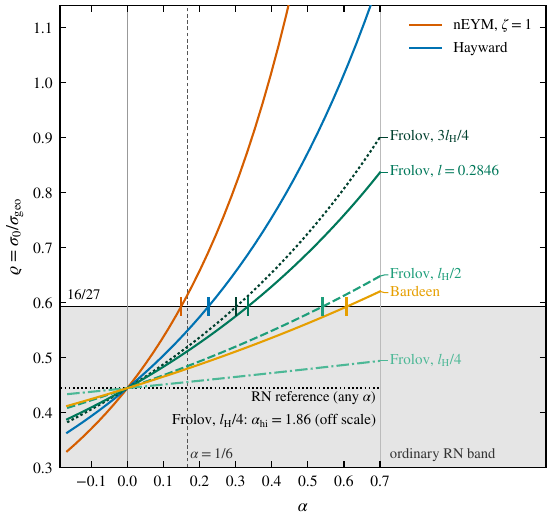}\label{fig:other:a}}
\hfill
\subfloat[\enspace $b_g=3\rh$ line]{
\includegraphics[width=0.485\textwidth]{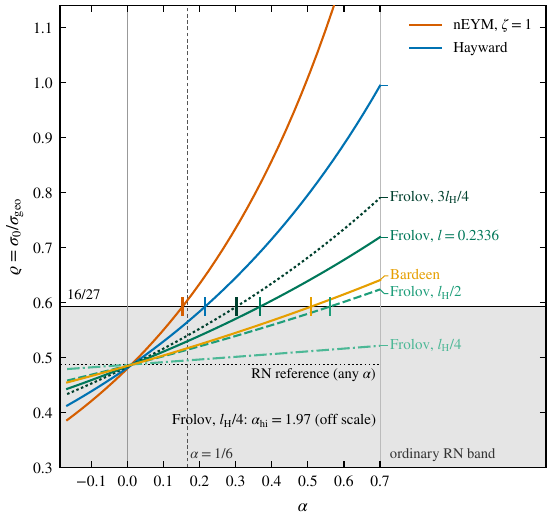}\label{fig:other:b}}
\caption{Zero-frequency ratio $\varrho=\sigma_0/\sgeo$ versus the probe scalar coupling $\alpha$ for the matched configurations in Tables~\ref{tab:other-bc} and \ref{tab:other-bg}. Panel (a) shows the $b_c$ line, and panel (b) shows the $b_g$ line. The gray band is the RN band~\eqref{eq:band}, the dashed vertical line marks $\alpha=1/6$, and vertical ticks mark $\alpha_{\rm hi}$. The curves end at $\alpha=0.7$. On the $b_g$ line, each configuration uses its own $b_c$, so the curves do not coincide exactly at $\alpha=0$.}\label{fig:other}
\end{figure}

Tables~\ref{tab:other-bc} and \ref{tab:other-bg} and Fig.~\ref{fig:other} show that, with the conformal probe, every Hayward, Bardeen and Frolov configuration lies inside the RN band on both lines. On each line, the Hayward configuration lies closest to the upper edge, and only the two nEYM configurations at $\zeta=1$ lie outside the band. With the negative coupling, all matched configurations, including the nEYM ones, remain above the lower edge. The difference between these families is quantified by the exterior integral $I$ and the crossing threshold $\alpha_{\rm hi}$.

From Tables~\ref{tab:other-bc} and \ref{tab:other-bg}, we find that $\alpha_{\rm hi}$ decreases with increasing $|I|$, with a nearly constant product $\alpha_{\rm hi}|I|$ along each line. On the $b_c$ line, $\phi_\star=\sqrt3/2$ is common to all configurations. Equation~\eqref{eq:alphahi} then gives
\begin{equation}
1-\frac{\sqrt3}{2}\le\alpha_{\rm hi}|I|\le\ln\left(\frac{2}{\sqrt3}\right),\qquad [1-\sqrt3/2,\,\ln(2/\sqrt3)]\simeq[0.133975,0.143841].
\label{eq:alphahi-product}
\end{equation}
At the conformal coupling with $\alpha=1/6$, a necessary condition for crossing the upper edge is $|I|>6(1-\sqrt3/2)$, while $|I|>6\ln(2/\sqrt3)$ is sufficient. The nEYM value $|I|=0.929$ satisfies the sufficient condition, while the largest value among the other families, $|I|=0.617$ for Hayward, lies below the necessary threshold. On the $b_g$ line, $\phi_\star$ varies with $b_c$, and the observed products give an empirical threshold $|I|\simeq0.57$--$0.61$, which is again exceeded by the nEYM configuration. Thus, the larger exterior integral accounts for the nEYM crossing on both lines. The nEYM metric and the charged Frolov configurations have anti-de~Sitter cores, whereas the Hayward and Bardeen cores are de~Sitter. The absorption response, however, is determined by the exterior solution through $I$ and $\phinf$, as quantified in the tables.

To extend the comparison beyond the matched configurations, we vary $l$ for Hayward black holes, $g_{\rm B}$ for Bardeen black holes and $(l,q)$ for Frolov black holes, with the conformal probe and the negative coupling. We measure departure from extremality by
\begin{equation}
\tau\equiv f'(\rh)\rh.
\label{eq:tau}
\end{equation}
Each nEYM contour samples 71 $q^2$ values per $\zeta$. We sample the Hayward and Bardeen configurations more densely near the parameter endpoints and check the Frolov solutions close to extremality.

With the conformal probe, the Hayward and Bardeen configurations examined do not exceed the upper band edge. Frolov black holes cross this edge in a thin layer adjacent to the extremal boundary, where $\tau<7.6\times10^{-5}$.

For Bardeen black holes with $g_{\rm B}>1/2$, $R$ changes sign in the exterior, and we obtain the response by direct integration of Eq.~\eqref{eq:static}. With the conformal probe, $\varrho$ falls below the lower edge for $g_{\rm B}>0.641$. Above $g_{\rm B}=0.680$, it lies below that edge already for the minimally coupled scalar, so that the geometry itself produces the crossing. With the negative coupling, Bardeen black holes exceed the upper edge close to extremality. The negative coupling also drives near-extremal nEYM, Hayward and Frolov configurations below the lower edge, where their minimally coupled counterparts remain above it. The throat behavior below explains this trend for nEYM and Frolov black holes. For Hayward black holes, whose extremal horizon has $R_h=0$, $\varrho$ tends to a finite value below the lower edge.

\subsection{Near-extremal behavior}
\label{sec:throat}

Close to extremality, where $\tau\to0$, the exterior develops a long throat, and the static response there obeys a simple scaling law. The throat near an extremal horizon is given by AdS$_2\times S^2$, with AdS$_2$ radius $L=(2/f''_{\rm ext})^{1/2}$. For regular black holes, the AdS$_2$ and $S^2$ radii generally differ, as for black holes of nonlinear electrodynamics~\cite{Myung:2007xd}, and the Ricci scalar $R_h$ at the extremal horizon does not need to vanish. In the throat, the coupling term then acts as an effective mass, $m_{\rm eff}^2L^2=\alpha R_hL^2$. As $\tau\to0$ with the other parameters fixed, the static equation in the throat becomes a Legendre equation, as in Ref.~\cite{Guo:2026wia}, and matching its horizon-regular solution to the exterior gives
\begin{equation}
\varrho\propto\tau^{2s_+},\qquad s_+=-\frac12+\sqrt{\frac14+\alpha R_hL^2},
\label{eq:throat}
\end{equation}
where the exterior connection coefficient is assumed to be nonzero at infinity. The exponent is fixed by the conformal dimension of the scalar field in the AdS$_2$ throat, as for the temperature scaling of near-extremal Kerr absorption~\cite{Bredberg:2009pv} and the power laws of extremal perturbations~\cite{Gralla:2018xzo}, and here determines the zero-frequency ratio.

From Eq.~\eqref{eq:throat}, the sign of $\alpha R_h$ determines the near-extremal trend. For $-1/4<\alpha R_hL^2<0$, the effective mass is above the AdS$_2$ Breitenlohner--Freedman bound~\cite{Breitenlohner:1982jf}, so $\varrho$ diverges as $\tau\to0$. For $\alpha R_h>0$, it tends to zero, whereas $R_h=0$ gives a finite limit. The nEYM conformal probe also satisfies the global stability bound~\eqref{eq:stabilitybound}. At the extremal horizon, $R_hL^2=0$ for Hayward and RN black holes, and $R_hL^2=1$ for Bardeen black holes. For Frolov and nEYM black holes, we obtain
\begin{equation}
R_hL^2\big|_{\rm Frolov}=-\frac{4l^2(1-3l^2)}{1+9l^2-6l^4},\qquad R_hL^2\big|_{\rm nEYM}=-\frac{4(1-u)}{3(2-u)},
\label{eq:RhL2}
\end{equation}
where the nEYM value depends on $u=q^2$ along the extremal curve. For the Frolov and nEYM sequences considered below, these values lie in $(-2/3,0)$, giving $-1/4<\alpha R_hL^2<0$ at the conformal coupling.

\begin{figure}[!htbp]
\centering
\subfloat[\enspace $\alpha=+1/6$]{
\includegraphics[width=0.498\textwidth]{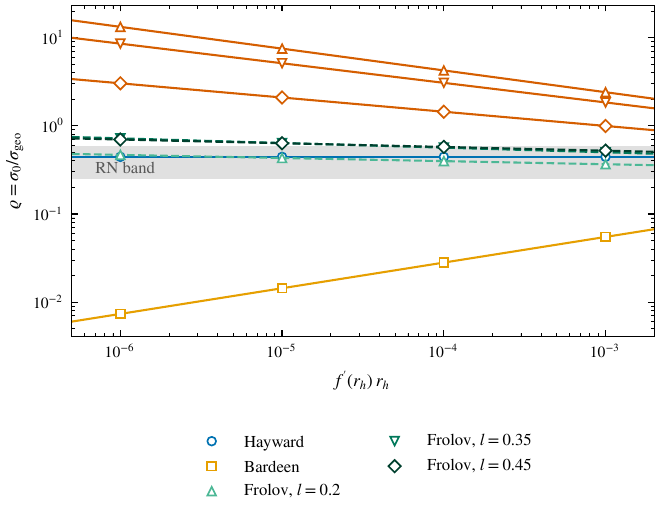}\label{fig:throat:a}}
\hfill
\subfloat[\enspace $\alpha=-1/6$]{
\includegraphics[width=0.472\textwidth]{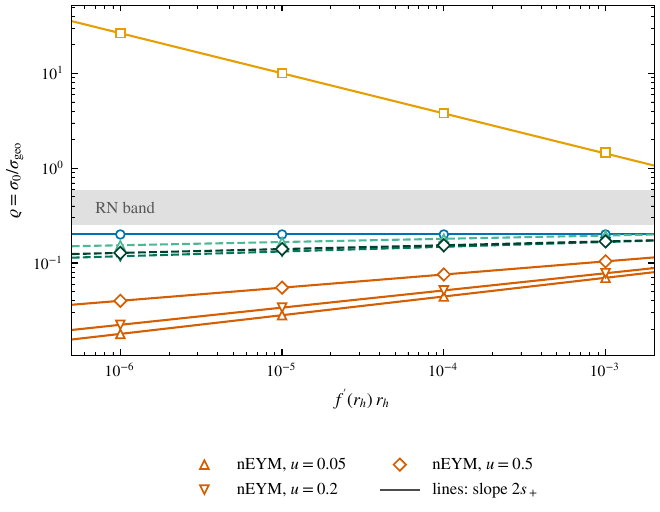}\label{fig:throat:b}}
\caption{Near-extremal throat behavior, Eq.~\eqref{eq:throat}. The ratio $\varrho$ versus $\tau=f'(\rh)\rh$ at fixed $l$ (Frolov) or $u=q^2$ (nEYM), and for the Hayward and Bardeen families. The legend is shared between the two subfigures: Fig.~\ref{fig:throat:a} lists the Hayward, Bardeen and Frolov sequences, while Fig.~\ref{fig:throat:b} is for  the nEYM sequences. Lines have the predicted slopes $2s_+$. Open symbols are computed values. The gray band denotes the RN band~\eqref{eq:band}.}\label{fig:throat}
\end{figure}

With the conformal probe, the Frolov and nEYM sequences examined cross the upper band edge sufficiently close to extremality, in agreement with Eq.~\eqref{eq:throat}. The small negative exponent makes $\varrho$ grow only slowly as $\tau\to0$, and the exterior connection coefficient sets where it crosses the upper edge. Bardeen black holes instead tend to $\varrho=0$, and Hayward black holes approach a finite value inside the band. With the negative coupling, the trends of the Frolov, nEYM and Bardeen families are reversed. Figure~\ref{fig:throat} shows Eq.~\eqref{eq:throat} for the four families, with fixed $l$ for Frolov black holes and fixed $u$ for nEYM black holes. The numerical slopes approach the exponents $2s_+$, and independent integrations confirm the displayed scaling.

In contrast, the nEYM upper-edge region of Sec.~\ref{sec:band} extends far from extremality. The numerical scan reaches $\tau\simeq0.965$, and the small-charge expansion~\eqref{eq:smallcharge} continues this region to $\tau\to1$ at fixed $\zeta>\zeta_0$. In this limit, the margin above $16/27$ vanishes linearly in $q^2$, with equality at the Schwarzschild endpoint. Thus, the nEYM and Frolov crossings occur at values of $\tau$ separated by more than four orders of magnitude. The response far from extremality is governed by the exterior integral $I$, whereas the near-extremal exponent is fixed by $R_hL^2$ and its normalization by the exterior connection coefficient.

\section{Finite-frequency absorption and scattering}
\label{sec:finite}

\subsection{Absorption cross sections}
\label{sec:response}

\begin{figure}[!htbp]
\centering
\subfloat[\enspace $\sabs/A_h$, $b_c=3\rh$ line]{
\includegraphics[width=0.561\textwidth]{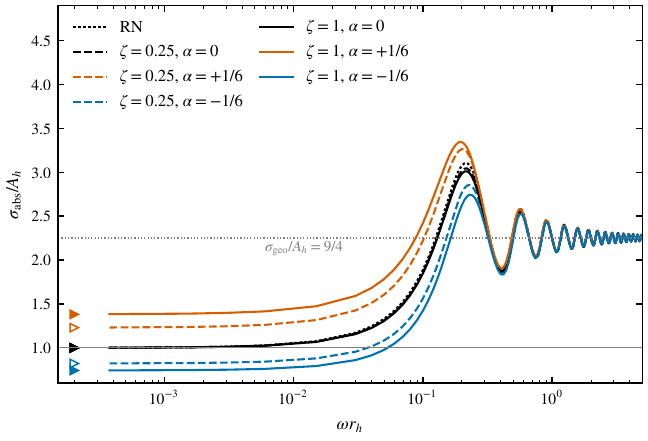}\label{fig:response:a}}
\hfill
\subfloat[\enspace $\sabs/\sgeo$, $3\le\omega\rh\le5$]{
\includegraphics[width=0.409\textwidth]{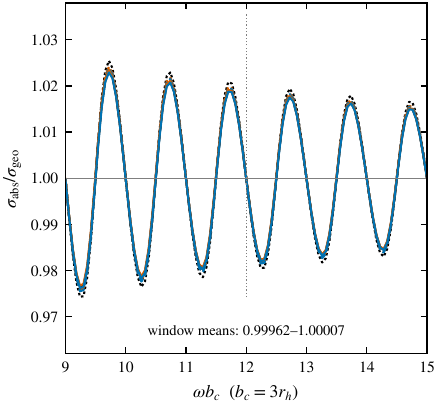}\label{fig:response:b}}
\caption{Absorption cross sections on the $b_c=3\rh$ line for the seven combinations. In panel (a), triangles mark $\sigma_0/A_h=\phinf^{-2}$ from Table~\ref{tab:zero-bc}, and the dotted line is $\sgeo/A_h=9/4$. Panel (b) shows $\sabs/\sgeo$ versus $\omega b_c$. The dotted vertical line separates the windows $3\le\omega\rh\le4$ and $4\le\omega\rh\le5$.}\label{fig:response}
\end{figure}

For a completeness, we compute the finite-frequency absorption spectrum on the $b_c$ line, for the RN reference and for $\zeta=0.25$ and $1$ with minimal coupling, the conformal probe and the negative coupling, giving seven combinations.  Figure~\ref{fig:response:a} shows that the curvature coupling modifies the absorption cross section mainly at low frequencies. The deviations from RN at equal $\omega\rh$ amount to tens of percent at the lowest frequencies, have opposite signs for the two couplings, and agree with the zero-frequency predictions $\sigma_0/A_h-1$ from Table~\ref{tab:zero-bc} to within one percent of these predictions. For $1\le\omega\rh\le5$, by contrast, they remain below one percent, comparable to the minimal-coupling residual of Sec.~\ref{sec:matched}, and the change relative to $\alpha=0$ for the same configuration is at most $0.38\%$.

At high frequency, Fig.~\ref{fig:response:b} shows that the seven curves oscillate around the geometric capture cross section, with the oscillation governed by $b_c$ as in Eq.~\eqref{eq:sigmahf}. In the two windows of that panel, the mean of $\sabs/\sgeo$ lies between $0.99962$ and $1.00007$ for all seven combinations. On the $b_c$ line, where $\sgeo=\pi b_c^2$ is common to all members, the curvature term leaves the mean high-frequency absorption unchanged within these windows. At fixed $\zeta$, the curves for $\alpha=0,\pm1/6$ are indistinguishable at this scale, while the RN reference has a slightly larger oscillation amplitude. Since $R\equiv0$ for RN, its cross section is independent of $\alpha$ and only the $\alpha=0$ curve is shown.

\begin{figure}[!htbp]
\centering
\subfloat[\enspace $E(\omega)$ at the lowest five frequencies]{
\includegraphics[width=0.457\textwidth]{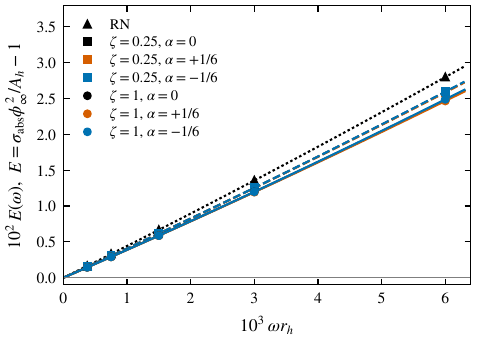}\label{fig:E:a}}
\hfill
\subfloat[\enspace free intercepts of the fits]{
\includegraphics[width=0.513\textwidth]{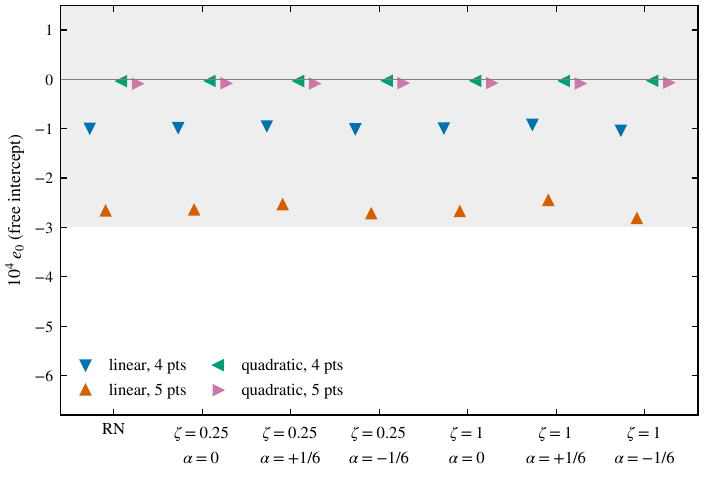}\label{fig:E:b}}
\caption{Approach to the zero-frequency normalization for the seven $b_c=3\rh$ combinations. Figure~\ref{fig:E:a} shows $E(\omega)$, Eq.~\eqref{eq:E}, at the five lowest frequencies ($\omega\rh\le6\times10^{-3}$), with free-intercept quadratic fits through all five points (lines). Figure~\ref{fig:E:b} indicates the free intercepts $e_0$ of linear and quadratic fits through the lowest four or five points. The shaded band marks $|e_0|<3\times10^{-4}$.}\label{fig:E}
\end{figure}

To examine the approach to the low-frequency limit~\eqref{eq:sigma0}, we define
\begin{equation}
E(\omega)=\frac{\sabs(\omega)\,\phinf^2}{A_h}-1,
\label{eq:E}
\end{equation}
which tends to zero as $\omega\to0$. The leading behavior of $E$ follows from the far-zone $\ell=0$ equation, which is a Coulomb equation with parameter $\eta=-2M\omega$ fixed by the $1/r$ term of $f$. The curvature term of  $\alpha R\propto r^{-7}$  does not contribute to it. Matching with  the regular and irregular Coulomb functions~\cite{Unruh:1976fm} gives
\begin{equation}
E(\omega)=2\pi M\omega+o(\omega),
\label{eq:slope}
\end{equation}
which is regarded as the first-order term of the Coulomb normalization factor
\begin{equation}
C_0^2(\eta)=\frac{2\pi\eta}{e^{2\pi\eta}-1}.
\label{eq:coulombC0}
\end{equation}
The coefficient $2\pi M$ is independent of $\alpha$ at fixed geometry, with a regular near-zone expansion in $\omega$ away from extremality and the static threshold $\alpha_c$. The same Coulomb factor appears in the massless limit of Unruh's cross section~\cite{Unruh:1976fm} and its RN counterpart~\cite{Benone:2017xmg}, and describes the s-wave enhancement of  grey-body factors~\cite{Cvetic:1997xv}. Here, it multiplies the static normalization $A_h/\phinf^2$. As shown in Fig.~\ref{fig:E}, $E(\omega)$ increases approximately linearly at low frequencies, with the largest slope for the RN reference. At $\zeta=1$ on the $b_c$ line, Eq.~\eqref{eq:slope} gives $2\pi M=3.82\,\rh$ for all three couplings, and the quadratic fits approach a zero intercept and this Coulomb slope.

\subsection{Differential scattering cross sections}
\label{sec:scattering}

Finally, we wish to  examine the additional scattering response to $\alpha=\pm1/6$ on the $b_g$ line for $\zeta=0.25$ and $1$. Table~\ref{tab:shape} uses the measures in Eq.~\eqref{eq:shape}, with $F$ the curvature-coupled differential cross section and $G$ the minimally coupled result for the same geometry. The full change is averaged over the two couplings, while the shape residuals are listed separately. To compare this response with the geometric differences from RN, the last column divides the shape residual in Table~\ref{tab:matched-scattering} by the larger of the two additional shape changes.

From Table~\ref{tab:shape}, the full relative change defined in Eq.~\eqref{eq:norms}, averaged over $\alpha=\pm1/6$, is $(0.48$--$4.29)\times10^{-3}$ at $\omega\rh=0.5$, $1$ and $2$ over $40^\circ\le\theta\le180^\circ$. At $\omega\rh=0.5$, this change consists mainly of an overall rescaling. After removing the best-fit amplitude factor, the additional shape change is smaller than the minimal-coupling difference from RN at all three frequencies. Thus, the angular pattern remains mainly determined by the geometry at these frequencies. The full change decreases with $\omega$, as the absorption response does.

\begin{table}[!htbp]
\caption{Changes induced by $\alpha=\pm1/6$ relative to $\alpha=0$ for the same configuration on the $b_g=3\rh$ line, over $40^\circ\le\theta\le180^\circ$. The full change is averaged over the two couplings. The shape columns give the two signs separately, and the final column shows the ratio of the minimal-coupling shape residual in Table~\ref{tab:matched-scattering} to the larger of the two additional shape changes.}
\label{tab:shape}
\centering
\small
\setlength{\tabcolsep}{6pt}%
\begin{tabular}{cccccc}
\hline\hline
$\zeta$ & $\omega\rh$ & full ($10^{-3}$) & shape, $+1/6$ ($10^{-4}$) & shape, $-1/6$ ($10^{-4}$) & shape ratio\\
\hline
0.25 & 0.5 & 2.79 & 6.7 & 6.8 & 3.9\\
0.25 & 1.0 & 0.83 & 7.1 & 7.2 & 3.9\\
0.25 & 2.0 & 0.48 & 4.3 & 4.3 & 27.0\\
1.00 & 0.5 & 4.29 & 10.0 & 10.3 & 4.4\\
1.00 & 1.0 & 1.29 & 10.6 & 10.9 & 3.8\\
1.00 & 2.0 & 0.71 & 6.4 & 6.5 & 27.8\\
\hline\hline
\end{tabular}
\end{table}

Consequently, Table~\ref{tab:compare} summarizes the two probes. The absorption entries give relative differences from RN at equal $\omega\rh$ on the $b_c$ line (Secs.~\ref{sec:matched} and \ref{sec:response}), except in the third row, which gives the change relative to $\alpha=0$ for the same configuration. The angular entries use Eq.~\eqref{eq:norms} on the $b_g$ line over $40^\circ\le\theta\le180^\circ$: the minimal-coupling column gives the shape residual relative to RN, and the $\alpha R$ column gives the further shape change relative to $\alpha=0$, over $\alpha=\pm1/6$ and $\omega\rh=0.5$, $1$, $2$. In the last row, the curvature-coupled values are for $\alpha=+1/6$ at $\zeta=1$.

\begin{table}[!htbp]
\caption{Summary of the absorption and scattering differences for the two probes. Paired entries correspond to $\zeta=0.25$ and $1$, respectively, and the final row gives the zero-frequency ratio.}
\label{tab:compare}
\centering
\small
\setlength{\tabcolsep}{4pt}%
\begin{tabular}{p{4.9cm}p{4.3cm}p{6.3cm}}
\hline\hline
\raggedright Quantity & \raggedright Minimal coupling ($\alpha=0$) & \raggedright $\alpha=1/6$ ($-1/6$)\tabularnewline
\hline
\raggedright $\sigma_{\rm abs}$, mean over $\omega\rh\le6\times10^{-3}$ & \raggedright $-0.08\%$, $-0.12\%$ & \raggedright $+22.9\%$ ($-17.9\%$), $+38.0\%$ ($-25.9\%$)\tabularnewline[3pt]
\raggedright $\sigma_{\rm abs}$, $1\le\omega\rh\le5$ & \raggedright $\le0.44\%$, $\le0.67\%$ & \raggedright $\le0.98\%$\tabularnewline[3pt]
\raggedright $\sigma_{\rm abs}$, $1\le\omega\rh\le5$, change relative to $\alpha=0$ & \multicolumn{1}{c}{--} & \raggedright $0.26\%$, $0.38\%$ (largest over the frequencies considered)\tabularnewline[3pt]
\raggedright $d\sigma/d\Omega$, shape, $\omega\rh=0.5$, $1$, $2$ & \raggedright $0.26\%$--$1.17\%$, $0.41\%$--$1.81\%$ & \raggedright further $(0.4$--$1.1)\times10^{-3}$\tabularnewline[3pt]
\raggedright $\varrho$ & \raggedright $4/9$ ($b_c$ line), inside the RN band & \raggedright $0.614$ ($b_c$), $0.604$ ($b_g$) at $\zeta=1$\tabularnewline
\hline\hline
\end{tabular}
\end{table}

\section{\NoCaseChange{CONCLUSIONS AND DISCUSSIONS}}
\label{sec:conclusion}

In this work, we have investigated the absorption and scattering of nonminially coupled scalar waves by nEYM black holes using the partial-wave method, with the characteristic length scales determined by null geodesics.
This was done within the nonmimal scalar coupled to the nEYM theory with curvature coupling constant $\zeta=\xi/r_h^2$ to YM fields.  
For a minimally coupled scalar, matching the horizon radius and the critical impact parameter with those of  RN black hole yields similar absorption spectra.  Matching of the horizon radius and the glory impact parameter likewise gives similar angular scattering patterns, even though their overall magnitudes remain different. Introducing the $\alpha \phi^2 R$ coupling with $\alpha=\pm1/6$ produces a more pronounced change in the low-frequency absorption, while its effect on the angular distributions is weak at the frequencies considered.

The zero-frequency response was described  by the horizon-normalized static solution through $\sigma_0=A_h/\phinf^2$.  Since $R<0$ in the nEYM exterior, positive coupling on the stable branch enhances this cross section, whereas negative coupling suppresses it. The bound of $\alpha_c\ge2/9(>1/6)$ ensures that the conformal probe with $\alpha=1/6$ remains stable throughout the nondegenerate nEYM domain.  Combining the zero-frequency with  geometric capture cross sections provides  the scale-invariant ratio $\varrho=\sigma_0/\sgeo$. Any nondegenerate RN black holes satisfy the bound of  $1/4<\varrho\le16/27$, independently of $\alpha$, because of $R\equiv0$. At conformal coupling with $\alpha=1/6$, nEYM black holes exceed the upper edge in a region extending far from extremality.  Hence, no member of the nondegenerate RN family can reproduce both asymptotic cross sections of these configurations.

On the other hand, the comparison with Hayward, Bardeen and Frolov black holes related the differences in absorption to the exterior curvature for each model.  At conformal coupling, the Hayward configurations examined remain inside the RN band, while near-extremal Bardeen configurations cross its lower edge. For the Frolov configurations examined, crossing the upper edge is confined to a narrow region close to extremality, where the long near-extremal throat of AdS$_2\times S^2$ governs the static response. The nEYM crossing also occurs far from the extremality, where the integration  $I$ controls the scalar response and $4r_h^2/b_c^2$ sets the geometric margin to the RN bound.  We found that the low-frequency cross section probes the exterior response, while high-frequency oscillations track the capture scale.

As a further extension, one may study massive or complex  scalar fields as well as  rotating backgrounds to examine how these properties affect the matched cross sections.  Including the scalar backreaction would also allow the nonlinear development of the zero-mode instability to be investigated. Moreover, the enhancement of low-energy gray-body factors is  motivated to compute  the Hawking spectrum and evaporation~\cite{Calza:2025yfm}. The crossings far from the extremality  may occur for $\rh$ of order $\sqrt\xi$. If the curvature coupling  $\xi$ is microscopic, the corresponding application confines to small black holes, including possible primordial black holes.

\medskip

{\bf Acknowledgments:} This research is supported by the National Natural Science Foundation of China (NNSFC) (No.12365009), Natural Science Basic Research Program of Shaanxi Province (Program No. 2026JC-YBMS-0083) and Jiangxi Provincial Natural Science Foundation (No.20262BAC240347). Y.~S.~Myung was supported by the National Research Foundation of Korea (NRF) grant funded by the Korea government (MSIT) (RS-2022-NR069013).

\par
% keep outside \begingroup
% REVTeX selects its standard APS bibliography style.
\linespread{1.12}\selectfont
\setlength{\bibsep}{6pt plus 1pt minus 1pt}
\bibliography{references_revtex}
\end{document}